# Emirates Lunar Simulant: A High-Fidelity Geochemical Lunar Simulant Derived from the Semail Ophiolite, United Arab Emirates

Vigneshwaran Krishnamoorthi[a], Dimitra Atri[a,*], Noora AlMarei[a], James Weston[b], Meshack Moseti[a], Bani Pala[a] and Zinah Alhnawi[a]

[a]Space Exploration Laboratory, Center for Astrophysics and Space Science, Research Institute, New York University Abu Dhabi, PO Box 129188, Abu Dhabi, United Arab Emirates

[b]Core Technology Platform, New York University Abu Dhabi, PO Box 129188, Abu Dhabi, United Arab Emirates

[*]Corresponding author: Dimitra Atri (atri@nyu.edu)

## Key Points

- We developed the Emirates Lunar Simulant for highland and south polar regolith using rocks locally sourced in the United Arab Emirates.
- Unlike sodic terrestrial simulants, it reproduces the low silica, low sodium, and high alumina chemistry of lunar highland regolith.
- Blending anhydrous local mineral feedstocks enables customizable simulants for lunar payload testing and resource extraction studies.

## Abstract

Lunar dust challenges encountered during the Apollo missions highlight the need for high-fidelity regolith simulants to evaluate hardware, surface infrastructure, and in situ resource utilization (ISRU) technologies for sustained lunar exploration. In this study, we developed the Emirates Lunar Simulant (ELS), an anorthosite-based simulant sourced from the Semail Ophiolite, United Arab Emirates (UAE). A systematic survey of anorthosite-bearing layered and younger gabbro sequences across the UAE section of the ophiolite, combined with X-ray fluorescence (XRF) geochemical screening, identified an anorthosite (AN2) with highly calcic plagioclase ($An_{96\text{-}100}$) as the most suitable analogue for the lunar highland crust. Mg-rich dunite, pyroxenite, and basalt from the ophiolite were characterized as mafic component analogues. Using Apollo 16 regolith 64501 and Chandrayaan-3 Alpha Particle X-ray Spectrometer (APXS) data as compositional targets, we blended these lithologies to produce two primary simulant formulations: a highland simulant (ELS-H) and a south polar simulant (ELS-S). The rocks, minerals, and simulant formulations were analyzed using XRF, powder X-ray diffraction (PXRD), ultraviolet-visible-near-infrared (UV-Vis-NIR) reflectance, Fourier-transform infrared (FTIR) spectroscopy, and thermal conductivity measurements. ELS-H reproduces the $SiO_2$ and $Al_2O_3$ contents of Apollo 16 highland regolith to within 1-2 wt%, while ELS-S (ELS-SV1) matches the Chandrayaan-3 APXS $SiO_2$, $Al_2O_3$, and CaO values within measurement uncertainty. These results establish the Semail Ophiolite as a regional source of compositionally representative lunar analogues and ELS as a promising geochemical simulant for lunar experiments, mission technology development and testing, and ISRU research.

## Plain Language Summary

The Moon is covered by a layer of loose rock and fine dust called regolith. During the Apollo missions, this dust stuck to spacesuits and damaged equipment. Before going back to the Moon, we need to test new machines and tools on material similar to real lunar regolith. Returned Moon samples are very rare, so we prepare lunar regolith simulants from natural Earth rocks. In this study, we collected rocks from mountains in the United Arab Emirates and found that some of them are very similar in composition to rocks on the Moon. We studied their chemistry and mineralogy and found that they are a promising material for making lunar regolith simulants. We used these rocks to prepare the Emirates Lunar Simulant in two main types, representing the lunar highlands and the lunar south pole. These simulants will help test equipment and support research for future Moon missions.

## 1. Introduction

The lunar surface is broadly divided into two major geological terrains: the ancient, bright, anorthosite-rich highlands and the younger, dark, basaltic Mare. The United Arab Emirates (UAE) hosts the Semail Ophiolite, which exposes sequences of oceanic crust and upper mantle rocks with potential mineralogical and geochemical similarities to lunar lithologies (Krishnamoorthi et al., 2025). This study explores the Semail Ophiolite as a terrestrial source of lunar analogue materials. The primary focus is to identify suitable rock sources for the lunar highlands and to develop a high-fidelity lunar regolith simulant. The Apollo 16 mission returned approximately 96 kg of lunar highland samples, which, together with lunar meteorites, constitute the primary record of lunar highland material available on Earth. However, these materials remain scarce and scientifically valuable, which limits their availability for large-scale or destructive experimental studies. The lunar highlands are dominated by high-purity ferroan anorthosite (Dowty et al., 1974), whereas terrestrial anorthosites are relatively limited and generally enriched in silica and sodium (albite solid-solution mixture) (Roy et al., 2025). Therefore, identifying high-purity terrestrial anorthosite sources is essential for developing high-fidelity lunar regolith simulants to support future lunar exploration.

Early interpretations and studies compared the Moon to an albite-depleted Skaergaard-type layered intrusion (Saxena et al., 1977). However, subsequent lunar sample studies revealed a more complex crustal evolution involving distinct magmatic suites, comparable to or greater than that of the Bushveld

Complex (Wood et al., 1970; Warren, 1990). Terrestrial anorthosites from Greenland (Hoffmann et al., 2012), the Bad Vermilion Lake Anorthosite Complex in Canada (Ashwal et al., 1983; Zhou et al., 2016), the Sittampundi Anorthosite Complex in India (Anbazhagan et al., 2021), Western Australia (Myers, 1988), West Africa (Berger et al., 2013), and the Bushveld Igneous Complex of South Africa (Maier et al., 2016) exhibit mineralogical and geochemical similarities to lunar anorthosites (Windley, 1970; Sotiriou et al., 2024), particularly calcic plagioclase, low $TiO_2$, and high $Al_2O_3$ contents. Nevertheless, their petrogenetic histories differ substantially. Terrestrial anorthosites also typically exhibit lower plagioclase anorthite (An) contents, lower CaO, and higher $SiO_2$, limiting their compositional fidelity as lunar highland analogues (Windley, 1970; Sotiriou et al., 2024). Our investigation focuses on anorthosite-rich lithologies within the gabbroic sections of the Semail Ophiolite. A key contribution of this study is the development of geochemically representative lunar simulants using relatively young terrestrial anorthosite. The UAE anorthosite (~95–96 Ma; Ambrose & Searle, 2019) is much younger than lunar anorthosite (~4.3 Ga; Borg et al., 2011); nevertheless, its mineralogical and geochemical characteristics make it a promising analogue for lunar highland materials despite differences in geological origin and formation history. Additionally, ultramafic and volcanic sections in the Semail Ophiolite were explored to identify suitable sources of lunar accessory minerals and rocks, particularly olivine, pyroxene, and basalt, for lunar simulant development. Using locally sourced geological materials from the United Arab Emirates, we produced lunar regolith simulants, designated the Emirates Lunar Simulant (ELS) (Figure 5).

Plagioclase-enriched anorthosite rocks were identified during field investigations in 2024, and a preliminary version of the Emirates Lunar Simulant (ELS) was presented at the Lunar and Planetary Science Conference (Krishnamoorthi et al., 2025). Another recent study explored various sections of the Semail Ophiolite and evaluated gabbroic rocks as potential lunar simulant materials (Ito et al., 2026). However, that study did not identify anorthosite-rich rocks or propose them as specific source materials for simulant preparation. Bulk ophiolitic gabbros commonly contain secondary alteration minerals, raising concerns regarding their suitability for reproducing the mineralogical and geochemical characteristics of unaltered lunar crustal materials. In contrast, our field investigations identified relatively fresh anorthosite-rich rocks within the layered and younger gabbroic sequences, providing a clean source of plagioclase-rich material for lunar highland simulant production. Basaltic lithologies identified within the ophiolite will be further evaluated in future studies for mare simulant development.

Several anorthosite-based lunar simulants have been developed using terrestrial geological sources. These include Exolith Lab's GreenSpar-based materials and the LHS and LSP simulant series (Long-Fox et al., 2023); CSM-LHT-1 developed by the Colorado School of Mines using Greenland anorthosite (Long-Fox et al., 2023); ESA's LUMINA highland simulants, including Lumina-250 (Zemeny et al., 2024); the NU-LHT-1M, NU-LHT-2M, NU-LHT-2C, and NU-LHT-4M series developed using Stillwater anorthosite (Zeng et al., 2010); the Indian LSS-ISAC-1 simulant based on Sittampundi anorthosite (Anbazhagan et al., 2021); the Canadian OB-1 simulant using Shawmere anorthosite (Battler & Spray, 2009); and the Chinese NAO-1 and HUST-2 simulants associated with anorthosite-rich source materials (Li et al., 2009; Wang et al., 2025). Our Emirates Lunar Simulant represents an additional approach utilizing locally available geological resources from the UAE (Krishnamoorthi et al., 2025).

The preparation of high-fidelity lunar simulants requires relatively pure mineral source materials to reproduce the mineralogical and bulk geochemical compositions of lunar regolith. Although several lunar simulants have been developed worldwide, many are primarily designed to reproduce engineering and geotechnical properties, while achieving high geochemical fidelity remains challenging. The availability of high-purity, mineralogically suitable source materials is limited. This poses challenges for future lunar base development and for geochemistry-dependent studies such as in situ resource utilization (ISRU) experiments, including oxygen extraction, metal extraction, and regolith-based agriculture studies.

Building upon our preliminary work, the present study introduces and evaluates two developed formulations: the Emirates Lunar Simulant-Highland (ELS-H) and the Emirates Lunar Simulant-South Pole (ELS-S) (Figure 5). In addition, we investigate the potential to produce customized lunar simulants through controlled mixtures of naturally occurring rocks and minerals to represent the geochemical compositions of specific lunar landing sites. The development of locally sourced simulants is particularly relevant to the UAE's growing lunar exploration activities, including our space exploration laboratories experiments such as MAGLUNAR, ELECTRA, and ONION, in the upcoming lunar missions as well as laboratory investigations and future ISRU applications (Atri et al., 2025). The availability of high-purity source materials and flexible compositional adjustments provides an opportunity to develop mission-specific simulants within the UAE.

In this study, we characterize the geochemical compositions, mineralogical properties, visible-near-infrared (VIS-NIR) and Fourier-transform infrared (FTIR) spectral characteristics, and thermal conductivity of the developed Emirates Lunar Simulants. These investigations aim to evaluate their suitability for lunar analogue experiments, geochemical studies, and ISRU research. Future investigations will extend this work toward geotechnical characterization, the development of additional customized compositions, and the preparation of an Emirates Lunar Simulant-Mare (ELS-M) formulation.

## 1.1 UAE Geology

The eastern margin of the Arabian Plate is characterized by the uplifted ophiolitic sequence of the Semail Ophiolite (Oman-UAE Ophiolite), one of the world's well-preserved sections of oceanic lithosphere. This ophiolite exposes a complete oceanic crust-upper mantle succession, including layered and younger gabbros, sheeted dike complexes, and mantle dunites. In this study, we investigate gabbroic units from the UAE as potential lunar analogues, with particular emphasis on anorthosite-bearing lithologies. The gabbros are dominated by plagioclase and pyroxene, and locally contain plagioclase-rich thick layers, veins, swarms, and lenses ranging from centimeters to meters in thickness (Boudier & Nicolas, 2011; El Tokhi et al., 2016). Previous studies of the Oman-UAE Ophiolite have documented a range of gabbroic lithologies, including layered gabbro, gabbroic dikes, amphibole-vein-bearing gabbro, epidote-vein-bearing gabbro, prehnite-bearing gabbros, and metagabbros (Coogan et al., 2002; Boudier & Nicolas, 2011; Zhang et al., 2021). The crustal sequence of the gabbroic units in Wadi Haymiliyah comprises several lithological subdivisions (Yamasaki et al., 2006). Based on the classification of Yamasaki et al. (2006), the sequence includes layered gabbro, foliated gabbro, and upper gabbro units, which are characterized by a range of lithologies including gabbro, gabbronorite, olivine gabbro, amphibole-bearing gabbro, leucogabbro, and fine-grained microgabbro. The UAE gabbro section was interpreted slightly differently by Goodenough et al. (2013), who suggested that the layered gabbro and high-level gabbro units are largely obscured by younger gabbroic intrusions in the Hatta region. The Hatta gabbro lithologies include olivine gabbro, gabbronorite, gabbro, and pegmatitic gabbro (El Tokhi et al., 2016). Accordingly, we have investigated layered gabbro, high-level gabbro, and younger gabbro units. In this study, we focus on anorthosite bodies that have differentiated from the gabbroic sequence and represent potential lunar analogue lithologies. These anorthosites occur as layers, lenses, and swarms within the gabbroic units (Boudier & Nicolas, 2011; Ambrose & Searle, 2019). In the field, the whitish anorthosite layers contrast sharply with the surrounding darker gabbros and commonly grade into light-colored anorthositic gabbros, reflecting a gradual compositional transition between the two lithologies (Boudier & Nicolas, 2011). However, altered and prehnite-bearing anorthosites are also present alongside unaltered pure anorthosite.

Structurally, lower gabbros contain cross-cutting anorthosite lenses interpreted as injections of anorthositic melt, whereas the upper gabbros are characterized by abundant anorthosite swarms composed of folded thick layers and laminated thin lenses (Boudier & Nicolas, 2011). Studies of the Oman ophiolite section suggest that plagioclase An contents in the gabbroic rocks vary by outcrop: layered gabbro ($An_{83\text{-}87}$), gabbroic dikes ($An_{45\text{-}97}$), amphibole-rich veins ($An_{38\text{-}91}$), altered gabbro (An ~83), and metagabbro (An ~99). The plagioclase composition in the metagabbro has remarkably high An contents (averaging 99%) that are nearly pure anorthite (Zhang et al., 2021). In the UAE section, we identified fresh high-purity anorthosite bodies in a distinct skarn-like and cumulate setting and explored their use for lunar regolith simulant preparation (Krishnamoorthi et al., 2025).

Lunar highland regolith simulant preparation requires Mg-suite minerals such as olivine, pyroxene, and ilmenite, as well as volcanic basaltic rocks. For Mg-olivine mineral phases, we investigated coarse-grained harzburgite with subordinate dunite bands based on Goodenough et al. (2013). The mantle sequence is dominated by massive dunite bands that form its uppermost part. These dunites have been interpreted as residual mantle rocks produced by the extraction of orthopyroxene during partial melting in the Moho transition zone (Nicolas & Prinzhofer, 1983; Jousselin & Nicolas, 2000). Large intrusive bodies of wehrlite and metagabbro, accompanied by minor clinopyroxenite and dunite, have locally ascended from the Mixed Unit into the layered gabbro and into the upper crustal sequence (Benn et al., 1988; Goodenough et al., 2013). In the present study, field investigations were conducted within these mantle-derived accumulated monomineralic lithologies to collect representative dunite and pyroxenite samples for the preparation of lunar regolith simulants. Although the lunar highland crust is dominated by anorthositic rocks, mare basalt fragments are also present within the highland regolith. To represent this basaltic component, we investigated basalt sequences identified at Jabal Um Dhawan (possible pillow lava) and in the Dibba Haybi zone (alkali and tholeiitic basalts) (Jordan et al., 2008). These basalts were evaluated as candidate materials for preparing our lunar analogues and simulants.

## 2. Methodology

As discussed in the geological setting, extensive field investigations were conducted across the layered upper gabbro units in the Fujairah, Hatta, and Kalba regions. To preserve the integrity of the lunar analogue rock sources and ensure their sustainable use for simulant preparation, the exact sampling locations have not been disclosed.

Five anorthosite samples (AN1-AN5) were collected from different outcrops in the gabbroic section. The ophiolite sections have experienced extensive hydrothermal alteration, including some anorthosite bodies partially altered to prehnite-bearing assemblages. We therefore carefully mapped the field and collected only fresh, unaltered anorthosite samples. Olivine-rich (OLV7-OLV10) and pyroxene-rich (PYX6 and PYX6A) samples were collected from the dunite, wehrlite, and gabbroic units. Near Showka, a wehrlite exposure was identified, where two olivine-rich samples, one peridotite sample, and one pyroxenite sample were collected. Pillow lavas, alkaline intrusions, and sheeted dike intrusions within the ophiolite sequence were also investigated as potential basaltic source (Ba) materials for the lunar simulant. The basalt samples were collected near the Kalba region and Awhalah area, whereas the alkaline basalt samples were collected from the Ya‘kil and Dibba area of Fujairah. Based on field observations, we selected the alkaline basalt for use in this study.

To characterize the composition and purity of the anorthosite, olivine, pyroxene, and basalt samples, we used SEM-EDS, XRF, and PXRD.

**2.1 Scanning Electron Microscopy and Energy-Dispersive X-ray Spectroscopy (SEM-EDS):** Small rock fragments (<1 cm) were mounted on SEM stubs using conductive carbon tape (Figure 2). The samples were imaged under high-vacuum conditions using an Apreo field-emission scanning electron microscope operated at an accelerating voltage of 15 kV. EDS mapping analyses were performed to determine the elemental composition of the samples and compare the results with the XRF data. Elemental maps were acquired over areas of 200 × 200 µm and 3 × 3 mm. The elemental mapping chemistry and data are provided in Table 1, Figures 3 and 4, and Supporting Information Section 3 (Figures S3-S13). The figure panels show a secondary electron image, elemental maps for O, Si, Ca, Fe, Mg, Na, and Al, and the bulk composition of the mapped area.

**2.2 Powder X-ray Diffraction Analysis (PXRD):** Rock samples were finely ground using a zirconia mortar and pestle. Powder X-ray diffraction patterns were acquired using a Malvern Panalytical Empyrean 2 diffractometer with Cu Kα radiation ($\lambda$ = 1.5418 Å). A few milligrams of each powdered sample were analyzed at an operating voltage of 45 kV and a current of 40 mA. Diffraction patterns were recorded over a $2\theta$ range of 5°-80°, using a step size of 0.02° for 3 h 15 min. Mineral phases were identified using HighScore Plus software, and their relative abundances were estimated through semi-quantitative Rietveld refinement (Rietveld, 1969; Zhou et al., 2018). The mineral assemblages and crystallinity values were compared to assess the occurrence of amorphous phases and the degree of mineral alteration. The results have been provided in the repository (Krishnamoorthi et al., 2026).

**2.3 X-Ray Fluorescence (XRF):** Fine-grained rock powder (<125 µm) was mixed with cornstarch binder at a ratio of 4:1. A 10 g sample mixture was compressed into a pellet with a diameter of 20 mm and a thickness of 10 mm. XRF analysis was performed using a Rigaku NEX CG EDXRF spectrometer equipped with RPF-SQX software, which combines the Fundamental Parameters (FP) method with Rigaku Profile Fitting (RPF) technology for standardless semi-quantitative elemental analysis. The samples were analyzed under a helium atmosphere using Al, Mo, Cu (50 kV), and RX9 (25 kV) secondary targets, with a 20 mm diaphragm and acquisition times of 100-200 s. Elemental compositions were determined using RPF-SQX software, with total iron expressed as stoichiometric FeO. Light elements such as sodium showed lower levels in the standard Pellet Oxide method, up to a difference of ~1% compared with the Light Element Pellet Oxide–FP analysis method, and minor $ZrO_2$ (0.44-0.94 wt% in Table 2) reflects abrasion from the zirconia mortar and pestle during sample grinding. The major-oxide compositions of the source rocks and simulants are presented in Tables 2 and 3 and plotted against $SiO_2$ in Figure 7.

**2.4 Simulant Preparation:** We investigated the chemical composition of the source rocks and selected the most suitable samples based on XRF and PXRD results. The selected rocks were manually inspected and sorted to prepare a high-purity geochemical simulant. Anorthosite intrusion veins and altered samples were avoided. The collected rocks were crushed using a jaw crusher to produce grains smaller than 4 mm with sharp edges. The 4 mm grains were further ground using a pulverizer mill, producing particles smaller than 500 µm. The fine powders were collected and manually sieved to separate the grain sizes of each rock source, including anorthosite, pyroxene, olivine, and basalt. The ASTM E11 standard sieve set was used, consisting of No. 5 (4 mm), No. 10 (2000 µm), No. 18 (1 mm), No. 35 (500 µm), No. 60 (250 µm), No. 120 (125 µm), No. 170 (90 µm), No. 230 (63 µm), and a pan (<63 µm). The minerals and grain-size fractions were subsequently remixed according to the required lunar proportions. The mineralogical compositions and particle-size distributions are described in Sections 3.3 and 3.4 and Figure 6. The results have been provided in the repository (Krishnamoorthi et al., 2026).

**2.5 UV-Vis-NIR Spectroscopy:** VIS-NIR reflectance spectroscopy was performed across 200–2600 nm using a Shimadzu UV-3600i spectrophotometer equipped with deuterium ($D_2$) and tungsten (WI) lamps to obtain reflectance spectra of rock and lunar simulant samples. The instrument utilizes a double monochromator and three detectors (PMT, InGaAs, and PbS) for spectral measurements across the ultraviolet, visible, and near-infrared regions. The powdered samples were prepared by mixing 4 wt% rock powder with 96 wt% barium sulfate ($BaSO_4$) reflectance standard. Reflectance measurements were conducted using an integrating sphere with a sample illumination area of approximately 20 mm in diameter. A total of 14 rock and mineral samples and three lunar simulant samples were analyzed. The individual rock spectra, variations in Emirates Lunar Simulant spectra, and their characteristic absorption features are plotted using OriginPro and presented in Figures 8 and 9 and Supporting Information Section 2 (Figure S2). The data have been provided in the repository (Krishnamoorthi et al., 2026). The absorption feature observed at 1380 nm across all spectra may be attributed to atmospheric moisture adsorbed onto the $BaSO_4$ matrix during spectral acquisition. Therefore, FTIR spectroscopy was employed to further investigate the presence of hydrated mineral phases.

**2.6 Fourier-Transform Infrared (FTIR) Spectroscopy:** Mid-infrared attenuated total reflectance (ATR-FTIR) spectra of the powdered mineral, rock, and simulant samples were acquired over the 4000–400 $cm^{-1}$ range at a spectral resolution of 2 $cm^{-1}$ (30 scans per sample) using a Bruker INVENIO S spectrometer equipped with a Platinum diamond ATR accessory (A225/Q) and a room-temperature DLaTGS detector. Spectra are presented in Section 3.7 and Figure 10, and raw data files are provided in the repository (Krishnamoorthi et al., 2026).

**2.7 Thermal Conductivity:** Thermal conductivity measurements of the lunar simulant samples were performed using a C-Therm TCi thermal conductivity analyzer. The instrument utilizes the Modified Transient Plane Source (MTPS) technique with the H292 sensor, which employs a single-sided sensor to determine the thermal conductivity and thermal effusivity of materials. A short, constant heat pulse is applied to the sample through the sensor, and the resulting temperature response is recorded to determine thermal conductivity. Our measurements were performed at ambient room temperatures of 22.3–23.5 °C and atmospheric pressure. Under these conditions, gas conduction through the pore spaces dominates heat transfer in granular materials. The thermal conductivity results of the Emirates Lunar Simulants are presented in Section 3.8, and the data have been provided in the repository (Krishnamoorthi et al., 2026). Thermal conductivity values are reported in $W·m^{-1}·K^{-1}$.

## 3. Results and Discussion

This study consists of two parts: (1) exploring rocks from the UAE Semail Ophiolite, evaluating their potential as lunar analogues, and investigating monomineralic rocks for lunar simulant preparation, and (2) developing the Emirates Lunar Simulants and evaluating their geochemistry, spectral properties, and thermal conductivity as high-fidelity lunar geochemical simulants.

### 3.1 Field Observations and Petrological Characteristics

We investigated two distinct gabbroic units: layered gabbro and younger gabbro. Samples AN1 and AN3 were collected from a layered gabbroic unit containing light-colored anorthosite veins ranging from 5 to 30 cm in thickness. In this area, many of the anorthosites have been heavily altered by hydrothermal activity. However, a roadcut exposes a 25-cm-thick vein of unaltered anorthosite within the layered gabbro (Figure 1). The veins are grayish to light-toned in color. The anorthosite rock has a saccharoidal texture and is associated with a cumulate foliation of dark-green pyroxene grains (Figure 2). The sample shows clear evidence of gravitational settling of the pyroxene cumulate and anorthosite segregation from the mafic magma near the Moho transition zone of the lower crust (Boudier & Nicolas, 2011; Goodenough et al., 2013).

Several boulder-sized AN2 samples were collected from anorthosite skarn-like bodies within the younger gabbro sections (Figure 1). The outcrop occurs along the lower foothill and exhibits a skarn-like appearance between the gabbroic rocks. The anorthosites are massive and grayish, with a phaneritic texture, indistinct grain boundaries, and brownish inclusions (Figure 2). Minor late-stage hydrothermal alteration occurs along the margins, where prehnite has formed. However, the core remains relatively unaltered and consists of angular, fractured blocks of anorthosite. These high-purity anorthosites may have formed through magmatic differentiation and segregation of plagioclase-rich minerals within the gabbroic sequence, potentially associated with successive melt injections and crystallization as lenses and skarn-like bodies during the evolution of the oceanic crust. Centimeter-scale pyroxene-bearing gabbro patches also occur in the outcrop alongside high-purity anorthosite. At Al Huwaylat, we investigated a bright outcrop containing euhedral brown and green pyroxene crystals set in a white, plagioclase-rich matrix. The outcrop is in contact with layered gabbro, and its two-pyroxene assemblage suggests that it is a noritic anorthosite (Figure 1). Sample AN4 was collected from a skarn-like outcrop formed at the contact between the lower gabbro and layered gabbro units at Al Huwaylat. The sample consists of translucent to grayish, saccharoidal anorthosite (Figure 2), and the anorthosite matrix contains no visible pyroxene inclusions. A similar sample (AN5) was collected from the Al Huwaylat valley; it consists of coarse-grained anorthosite with pyroxene segregated along the margins of the anorthosite layers. We collected five anorthosite samples (AN1-AN5) from various sources and manually sorted the pure sections to evaluate their suitability as lunar anorthosite analogues. Their geochemical compositions are presented in Section 3.2.

Pyroxene samples were collected from the ultramafic section of the Showka region (PYX6) and the gabbroic section at Al Huwaylat (PYX6A), representing two distinct geological origins. PYX6 occurs as millimeter-sized, dark-green, bead-like grains with translucent, euhedral crystals, potentially containing ilmenite inclusions and accessory spinel grains (Figure 2). These pyroxenes occur as mineral segregations within the ultramafic section, forming intergranular accumulations in dunite outcrops. Such segregation produces nearly monomineralic pyroxenites. In contrast, PYX6A represents a massive, coarse-grained pyroxene-rich segregation within the gabbroic section, characterized by dark-green, slightly lenticular crystals (Figure 2). PYX6A represents a gabbro-hosted calcic pyroxene assemblage.

Olivine samples were collected from four major sources in the Showka region, including two dunite-related outcrops, a peridotite section, and olivine associated with a wehrlite unit. OLV7 represents an olivine- and pyroxene-rich peridotite, characterized by euhedral olivine crystals enclosed within a dark pyroxene-rich matrix. OLV8 was collected from a relatively pure dunite outcrop and exhibits a massive, compact texture rather than distinct individual grains (Figure 2). The olivine is slightly glassy and dark olive-green in color, with minor brownish surface weathering. OLV9 is associated with the PYX6 source and consists of dark greenish-olive minerals with segregated brownish grains, potentially representing pyroxene or more Fe-rich olivine (Figure 2). OLV10 consists of brownish olivine occurring as massive, euhedral crystals with brownish weathered surfaces (Figure 2).

We explored pillow lava basalts in the Kalba region, where tholeiitic basalts have undergone extensive seawater alteration. On the other hand, the Dibba volcanic zone of the Haybi Complex comprises alkaline basalts occurring as intrusive sills and tholeiitic pillow lavas overlying the alkaline units. We observed dark grayish-green rocks with a fine-grained flow matrix and scattered phenocrysts of alkaline basalt, which are relatively less altered (Figure 1). Barite and carbonate veins were observed in association with the outcrop. The Haybi alkaline basalts are reported to contain Ti-rich clinopyroxene (titanaugite), plagioclase, Fe–Ti oxides, amphibole, olivine, and biotite, with nepheline or analcime in some varieties (Searle et al., 1980; Searle, 1984, 1988). Although the Haybi basalt has mineralogical limitations as an analogue of lunar mare basalt, it provides a preliminary local source for ELS. Further exploration of relatively unaltered basaltic units is planned to improve the simulant's mineralogical and geochemical fidelity. These alkaline basalts are also a candidate source for the future Emirates Lunar Mare Simulant (ELS-M). The use of alkaline basalt is partly motivated by the JSC-1 lunar simulant, developed from glass-rich basaltic volcanic ash from the San Francisco Volcanic Field, Arizona, a region characterized by alkali olivine basalts (Moore & Wolfe, 1987; McKay et al., 1994).

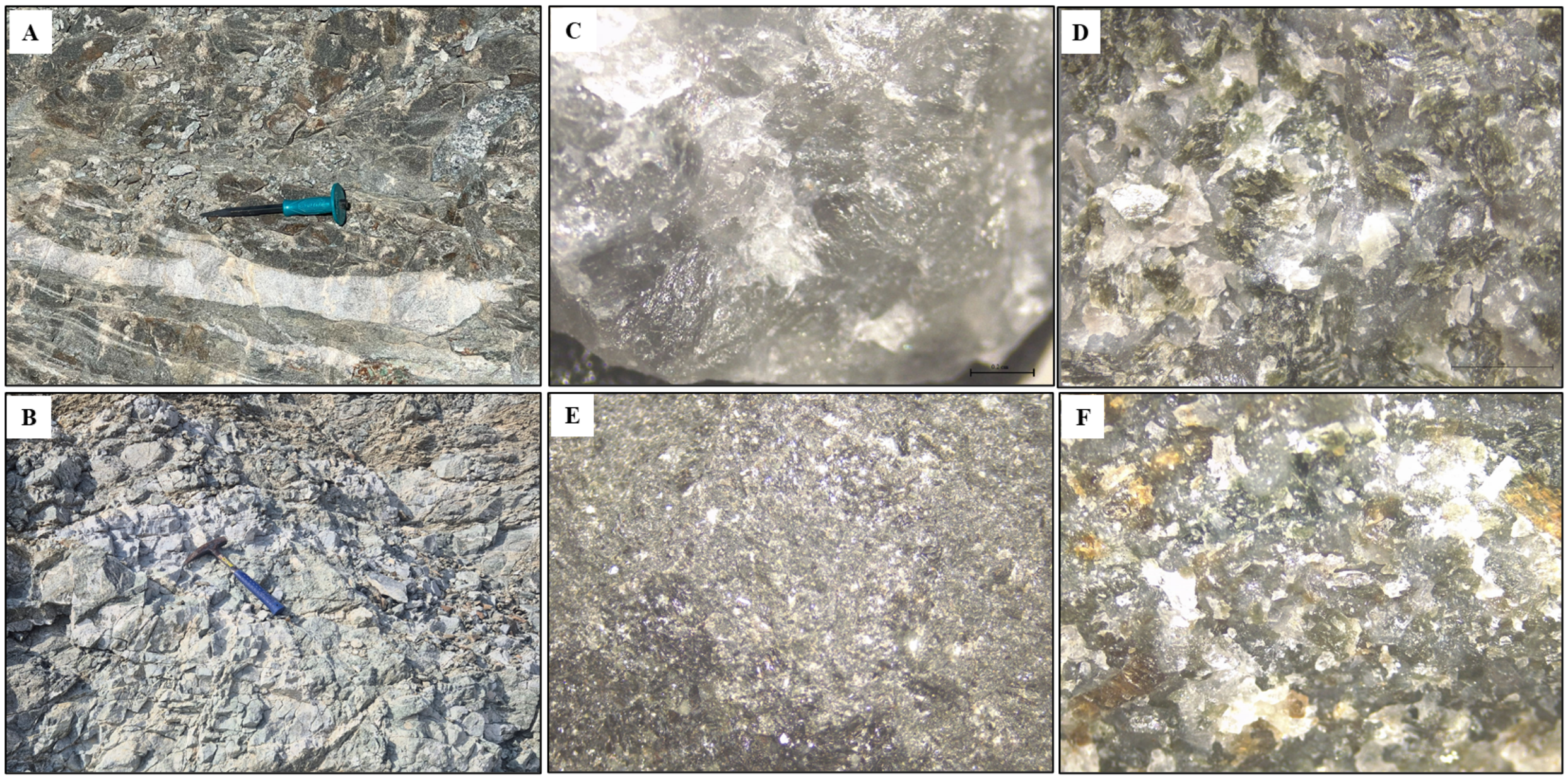

**Figure 1.** Field and petrographic features of the studied lithologies. (A) Field view of an anorthosite vein, about 25 cm wide, hosted within the layered gabbro sequence. (B) Anorthosite sample AN4 from the skarn-like zone associated with the younger gabbroic unit sequence. (C) Optical micrograph of anorthosite sample AN2 showing interlocking plagioclase grains (scale bar = 0.2 cm). (D) Optical micrograph of plagioclase- and clinopyroxene-bearing gabbro from the layered gabbro section. (E) Optical micrograph of alkaline basalt from the Dibba volcanic zone. (F) Optical micrograph of gabbronorite from the younger gabbroic unit, showing plagioclase, orthopyroxene (brown), and clinopyroxene (green).

## 3.2 Geochemistry

The geochemistry of the gabbroic-section rocks and the isolated monomineralic sections was evaluated using XRF, PXRD, and SEM-EDS mapping.

EDS mapping of a 200 × 200 μm area of the layered gabbroic anorthosite sample (AN1 gabbroic section sample) revealed overlapping Ca, Al, and Si distributions, corresponding to an anorthitic plagioclase composition of $An_{77}$. Overlapping Ca, Mg, Fe, and Si distributions were also observed, consistent with diopside pyroxene (Figure S3). Five 1 $cm^3$ layer sections were collected and analyzed by XRF, revealing variations in MgO content (Supporting Information Table S1). Normalized XRF results showed relatively higher $SiO_2$ (48.17–50.35 wt%) and $Na_2O$ (2.20–4.43 wt%) contents than pure anorthosite, along with moderate FeO concentrations. The PXRD results further support these observations, with the diopside content decreasing from 52.2 wt% to 6.8 wt% in the layered gabbro towards relatively pure anorthosite vein (AN1). The homogenized composition of these samples was evaluated as a natural layered anorthosite mixture (LAn mixture; Supporting Information Section 1.1). The downward increase in pyroxene abundance may be associated with gravitational crystal settling. The natural mixture of anorthosite and pyroxene makes this rock a potential source material for lunar gabbroic anorthosite simulants. However, the higher $SiO_2$ and $Na_2O$ contents and lower $Al_2O_3$ concentrations must be considered during simulant preparation. Nevertheless, this rock represents a promising local source of gabbroic material for lunar analogue studies.

EDS mapping of a 3 × 3 mm area of the gabbroic norite sample revealed a matrix dominated by overlapping Si, Al, Ca, and Na distributions, corresponding to plagioclase with an $An_{85-86}$ composition. Within the matrix, 11 pyroxene grains were identified, of which six exhibited overlapping Mg, Fe, and Si distributions, consistent with orthopyroxene, potentially enstatite. The remaining five grains showed overlapping Ca, Mg, Fe, and Si distributions with Al depletion, consistent with Ca-rich clinopyroxene, particularly diopside (Figure 3). XRF results indicated relatively higher FeO and lower $Na_2O$ contents, together with higher $SiO_2$ and lower $Al_2O_3$ concentrations (Supporting Information Table S1). The coexistence of orthopyroxene and clinopyroxene within an anorthitic plagioclase matrix supports the classification of this sample as gabbroic norite, a potential lunar analogue rock. Its relatively higher FeO and undetectable $Na_2O$ contents provide a closer geochemical resemblance to certain lunar crustal materials, suggesting its potential use as a simulant component. However, the higher $SiO_2$ and lower $Al_2O_3$ concentrations require further optimization for future lunar simulant preparation.

Although these rocks are suitable geochemical analogues, high-fidelity simulants require high-purity mineral mixtures. We therefore selected monomineralic rocks and extracted mineral-rich aggregate portions of the outcrop.

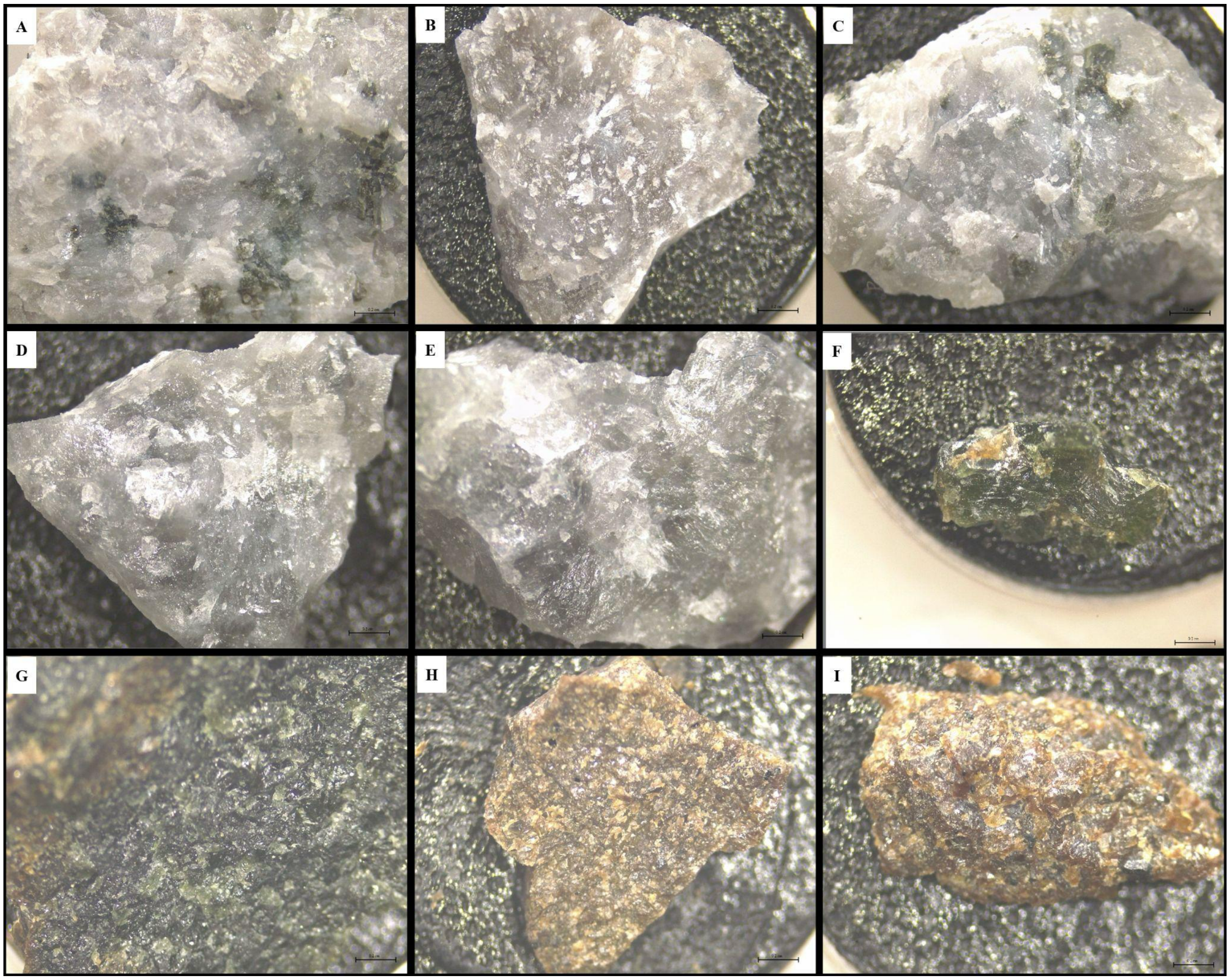

**Figure 2.** Optical microscope images (10× magnification; scale bars = 0.2 cm) of the mineral sources selected as lunar analogues: (A) AN1, anorthosite from layered gabbro with a saccharoidal texture of plagioclase and dark-green accessory pyroxene grains; (B) AN2, high-purity anorthosite with a glassy, massive phaneritic texture and brown inclusions of Fe-rich magnetite/ilmenite; (C) AN3, anorthosite with a saccharoidal texture and pyroxene grains; (D) AN4, medium-grained anorthosite with a saccharoidal texture and gray to transparent plagioclase; (E) AN5, coarse-grained anorthosite with transparent plagioclase; (F) PYX6, green pyroxenite with brown spinel inclusions, from the ultramafic (mantle) section of the ophiolite; (G) OLV8, dark-green Mg-rich olivine with slight weathering on the outer surface; (H) OLV9, olive-brown olivine with Mg-Fe-rich composition; and (I) OLV10, coarse-grained brown olivine with slightly altered grain boundaries.

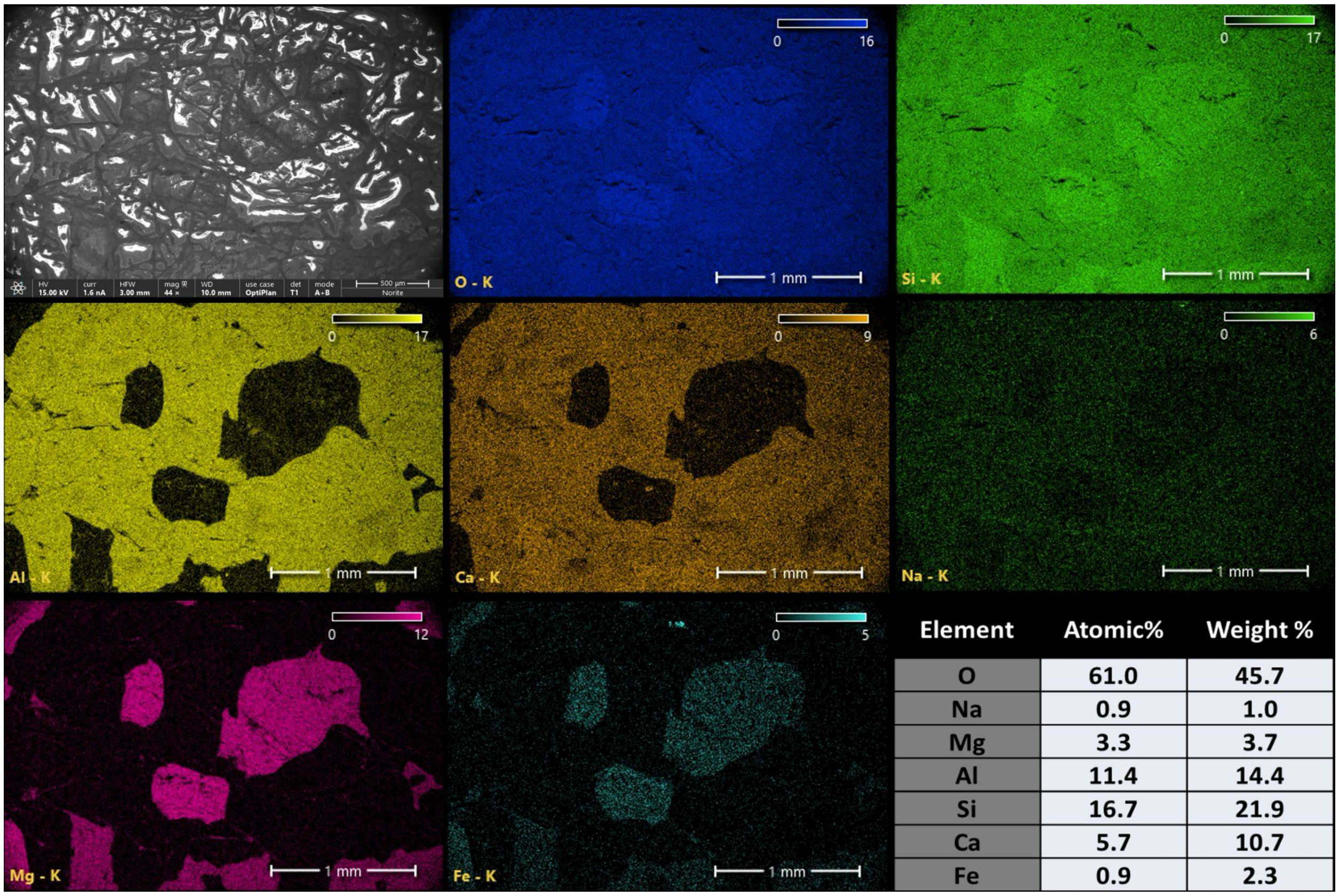

| Element | Atomic% | Weight % |
| --- | --- | --- |
| O | 61.0 | 45.7 |
| Na | 0.9 | 1.0 |
| Mg | 3.3 | 3.7 |
| Al | 11.4 | 14.4 |
| Si | 16.7 | 21.9 |
| Ca | 5.7 | 10.7 |
| Fe | 0.9 | 2.3 |

**Figure 3.** SEM image (15 kV) and EDS elemental maps of the gabbroic noritic anorthosite over a 3 × 3 mm area (scale bars = 1 mm). EDS maps show a plagioclase-dominated groundmass rich in Ca, Al, and Si, containing two pyroxene types. The large Mg-Fe-rich grains with little Ca are low-Ca pyroxene. The Mg- and Ca-bearing grains at the lower left are high-Ca (Ca-Mg-Fe) pyroxene. The inset table gives the bulk composition of the mapped area (wt%). Na is low (1.0 wt%), while Ca (10.7 wt%) and Al (14.4 wt%) are high. The calcic plagioclase composition (~$An_{86}$) makes the rock a close analogue of lunar noritic anorthosite.

**3.2.1 Plagioclase Source:** The XRF results indicate that AN2 has a high anorthite content and no detectable $Na_2O$, consistent with our field and petrographic observations. The relatively low $SiO_2$ contents of AN2, AN4, and AN5 (46.81, 47.60, and 46.93 wt%, respectively; Table 2) suggest that these samples are suitable anorthositic materials for lunar geochemical simulant production. These samples were collected from skarn-type anorthosite bodies associated with the margins of the younger and layered gabbro units. Their high $Al_2O_3$ contents (up to 31.51 wt% in AN2; Table 2) approach values reported for ferroan anorthosites from the lunar highlands. AN2 also contains a comparatively high CaO concentration (20.31 wt%), close to stoichiometric anorthite (20.16 wt% CaO) with minor diopside or mild in situ alteration. The PXRD results are consistent with the XRF findings, supporting the mineralogical assemblage of the AN2 sample, which consists of 98.4% anorthite and 1.6% diopside. Albite did not fit well during the initial refinement, although multiple refinement attempts indicated the possible presence of approximately 1-2% albite. Nevertheless, albite occurs only as a minor phase, and the rock represents a high-purity anorthosite with a mineralogical composition closer to pure anorthite than to a typical terrestrial anorthosite rock. The CaO contents of the skarn-type AN4 and AN5 samples are 18.50 and 18.81 wt%, respectively, making them suitable for use as lunar anorthosite analogues (Table 2).

In comparison, the layered-gabbro samples AN1 and AN3 contain higher $SiO_2$ concentrations of 51.16 and 49.11 wt%, respectively (Table 2). Although these values are higher than those of the preferred analogue materials, these samples may still be suitable for producing lower-grade lunar simulants for mechanical studies. AN1 and AN3 contain 2.33 and 1.28 wt% MgO, respectively, and 2.09 and 2.03 wt% FeO, respectively (with elevated CaO of 23.35 wt% in AN3 also indicating an accessory Ca-bearing phase). These elevated MgO and FeO concentrations indicate the presence of mafic minerals, most likely pyroxenes such as enstatite and diopside.

The sodium concentration is an important parameter in assessing the suitability of terrestrial anorthosites as lunar analogues. Apollo 16 samples contain relatively low $Na_2O$ concentrations, generally between approximately 0.4 and 2 wt% (Dowty et al., 1974; Anbazhagan et al., 2021; Roy et al., 2025). XRF detected higher $Na_2O$ concentrations in AN1 and AN3 (2.77 and 2.60 wt%), whereas $Na_2O$ was below the detection limit in AN2. AN4 and AN5 contain 2.54 and 2.65 wt% $Na_2O$, respectively. The relative proportions of the calcic (anorthite, An) and sodic (albite, Ab) plagioclase components were quantified from the XRF-derived An-Ab ratios. AN2 contains approximately 99% An and can therefore be classified as a nearly pure anorthite rock. AN4 and AN5 contain approximately 80% An, corresponding to bytownite-dominated anorthosites, and are considered suitable feedstock for lunar simulant preparation. In contrast, AN1 and AN3 contain 77.9% and 83.3% An, respectively.

EDS analyses and elemental mapping were therefore conducted over 200 × 200 µm areas to evaluate the mineral-scale distribution of Na and verify the anorthositic compositions (Figure 4). EDS analysis of AN2 detected 1.52 wt% elemental Na. The elemental maps show that most of the analyzed area is dominated by Ca, Al, and Si, consistent with a Ca-rich plagioclase composition. Sodium is locally concentrated along some grain boundaries and grain margins, indicating minor Na-bearing plagioclase or albite-rich components rather than a uniformly sodium-rich composition. This localized Na distribution makes AN2 a promising lunar analogue, despite the absence of detectable $Na_2O$ in the bulk XRF analysis.

EDS analysis of AN1 and AN3 revealed the presence of pyroxene grain inclusions. The AN1 sample, collected from the gabbroic section, exhibited 1.24 wt% Mg in EDS analysis and 2.33 wt% MgO in XRF analysis, whereas AN3 showed 0.10 wt% Mg and 1.28 wt% MgO, respectively (Figures S3 and S5). In EDS analyses, AN1 and AN3 also exhibited relatively high elemental Na contents of 2.28 wt% and 3.74 wt%, respectively (Table 1). These results indicate that AN1 and AN3 are less suitable sources of high-purity anorthosite for geochemical lunar simulant preparation. Nevertheless, they remain potential terrestrial analogues and may be considered as components in mechanical lunar simulant mixtures.

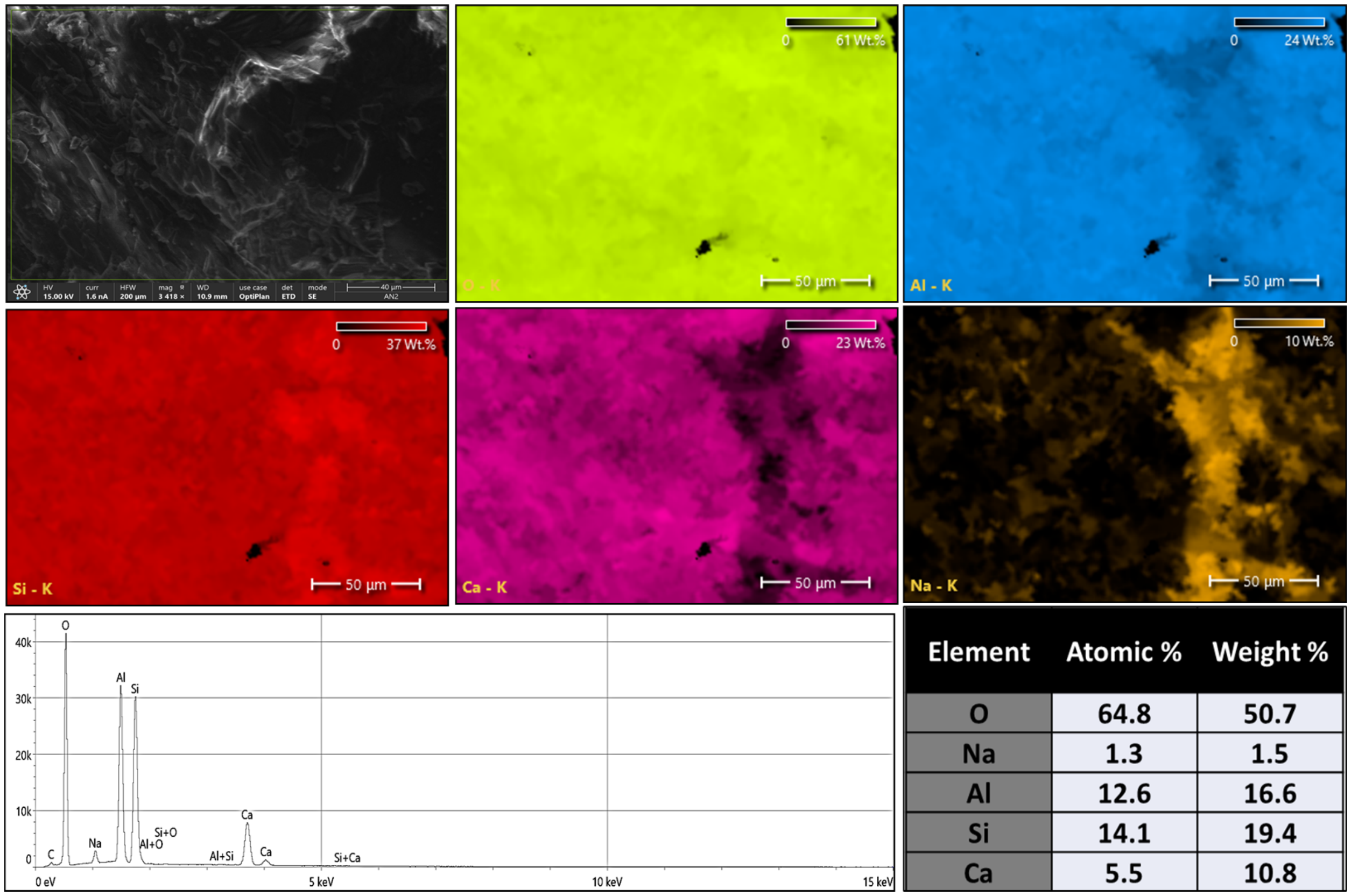

| Element | Atomic % | Weight % |
| --- | --- | --- |
| O | 64.8 | 50.7 |
| Na | 1.3 | 1.5 |
| Al | 12.6 | 16.6 |
| Si | 14.1 | 19.4 |
| Ca | 5.5 | 10.8 |

**Figure 4.** SEM image (15 kV), EDS maps, and spectrum (~200 µm field; scale bars = 50 µm) of anorthosite AN2, showing a plagioclase-only assemblage that contains a Na-enriched, Ca-depleted sodic domain, possibly from compositional zoning, a later sodic vein, or minor alteration. No Mg or Fe is detected. The local EDS composition (1.5 wt% Na, 10.8 wt% Ca, 16.6 wt% Al; $An_{81}$) reflects this sodic domain, whereas bulk XRF shows AN2 to be high-purity anorthite ($An_{98}$ - $An_{100}$) overall. After bulk crushing, the sodic domains add <~1 wt% Na, which remains within acceptable limits for a lunar anorthosite analogue.

**3.2.2 Pyroxene Source:** Two pyroxenite samples were investigated: PYX6A, associated with the gabbroic sequence, and PYX6, derived from the mantle peridotite section of the ophiolite. Their contrasting $Al_2O_3$ contents (7.16 wt% in PYX6A vs. 2.73 wt% in PYX6) are consistent with these different geological settings. PYX6 has high CaO (21.54 wt%) and MgO (17.41 wt%) and low FeO (4.13 wt%), indicating a Ca- and Mg-rich clinopyroxene composition close to diopside (Table 2). EDS elemental maps of PYX6 show co-located Mg, Ca, and Si, consistent with diopsidic clinopyroxene, while Ca-poor domains enriched in Mg, Fe, and Si indicate the presence of minor orthopyroxene, likely enstatite (Table 1; Figure S8). The lower Ca content in the EDS analysis compared with the bulk XRF composition reflects the contribution of these orthopyroxene domains within the mapped area. PYX6A has lower CaO (13.95 wt%) and MgO (15.37 wt%) and higher FeO (7.50 wt%) (Table 2). Its EDS maps show domains of co-located Mg-Fe-Ca-Si and Mg-Ca-Al-Si, indicating Ca-rich clinopyroxene together with an Al-bearing phase (Figure S9). The $Al_2O_3$ equivalent obtained by EDS (~6-7 wt%) agrees well with the bulk XRF value, confirming that Al is hosted within the ferromagnesian silicate fraction. This composition is consistent with aluminian augite intergrown with clinopyroxene, although a contribution from calcic amphibole cannot be excluded on chemical grounds alone. PXRD confirms that both samples contain more than one pyroxene phase, with the dominant phases in agreement with the EDS observations. Because the lunar analogue requires a Ca-rich clinopyroxene, PYX6 was selected for simulant production, as it has the highest Ca content and the lowest Al content of the two samples. Future work will examine a broader range of pyroxenes from the ophiolite to further improve the mineralogical fidelity of the simulant.

**3.2.3 Olivine Source:** Four olivine samples were collected. Three of them (OLV8-OLV10) were olivine-rich and came from the dunite and wehrlite sections of the ophiolite, and these were selected for further investigation. All three are magnesian, with bulk XRF compositions of $Fo_{86-87}$ and EDS compositions of $Fo_{84-91}$. The fourth sample, OLV7, is a magnesian peridotite (~Fo92); it was therefore excluded, and its data are given in Supporting Information Section 3 (Figure S10). OLV8 is a nearly monomineralic dunite containing 44.75 wt% MgO and 12.35 wt% FeO, with very low CaO (0.22 wt%) and $Al_2O_3$ (0.31 wt%). EDS maps show Mg, Si, and O spread evenly, with only slight variation in Fe. The olivine composition is about $Fo_{87}$. Ca is very low and occurs only in a few small domains, pointing to traces of clinopyroxene. OLV9 and OLV10 have higher bulk CaO (~1.54-1.57 wt%) than their olivine grains, indicating minor clinopyroxene (~5 wt%). This is consistent with their field context: OLV9 occurs next to pyroxene-rich layers, and OLV10 is a brown, coarse-grained dunite collected near the dunite-wehrlite contact and close to a pyroxene vein. In OLV9, the olivine is slightly more Fe-rich than in OLV8, at about $Fo_{84}$, the lower end of the range. A clinopyroxene-rich domain mapped elsewhere in the same sample shows that OLV9 is olivine-dominated with locally developed clinopyroxene. OLV10 contains the most magnesian olivine (about $Fo_{91}$), more magnesian than its bulk composition. This is consistent with part of the Fe being held in Fe-oxide alteration phases, which also explain the sample's brown color and patchy Fe distribution. Because OLV8 has the highest olivine purity and the smallest contribution from clinopyroxene and alteration phases, it was selected as the principal olivine source for simulant production.

### 3.2.4 Basalt Source

We investigated several basaltic sources in the field, most of which showed hydrothermal alteration from interaction with water. The tholeiitic pillow lavas, in particular, showed extensive epidote veining. However, we identified a relatively less altered alkaline basaltic lava in the Dibba zone (Figure 1). This basalt contains euhedral dark amphibole and pyroxene crystals, along with secondary silica and carbonate mineralization. XRF analysis shows a silica-poor, alkali-rich composition: 39.8 wt% $SiO_2$, 15.9 wt% $Fe_2O_3$ (14.3 wt% FeO equivalent), 13.9 wt% CaO, 11.0 wt% $Al_2O_3$, 10.2 wt% MgO, 3.49 wt% $TiO_2$, 3.07 wt% $Na_2O$, and 1.08 wt% $K_2O$. The low silica together with high Ti, Ca, Mg, and alkalis indicates an alkaline, clinopyroxene-rich basalt (basanite-ankaramite type) rather than a tholeiite. The high CaO, MgO, and $TiO_2$ point to abundant Ti-rich clinopyroxene (titanaugite), while the Fe and Ti contents indicate Fe-Ti oxides such as magnetite and ilmenite. $Al_2O_3$ and $Na_2O$ are mainly hosted in plagioclase, and $K_2O$ may reside in kaersutite and pargasite amphibole.

PXRD phase quantification gives pyroxene (54.1 wt%; diopside 25.2%, pigeonite 16.2%, and augite 12.7%), plagioclase (29.9 wt%; albite 17.1% and anorthite 12.8%), and amphibole (15.9 wt%; pargasite). The Ca-rich pyroxenes are probably Ti-rich diopside-titanaugite. A broad amorphous hump in the pattern, likely from volcanic glass or poorly crystalline alteration products, adds further uncertainty to the quantification. Accessory magnetite, ilmenite, and possibly barite may also be present, along with secondary silica and calcite from hydrothermal alteration. This mineral assemblage is consistent with the alkaline Haybi volcanics described by Searle et al. (1980) and Searle (1984, 1988). Because of its secondary alteration minerals, this basalt has limitations as a direct mineralogical analogue for lunar mare basalt. However, its $TiO_2$ content (~3.5 wt%) falls within the range of low-Ti mare basalts, which makes it a useful local source for a lunar simulant made from in situ UAE resources. We therefore use a minor proportion of this basalt in ELS-H, and in future work we will explore remelting it, rather than using it as a raw powder, to prepare geochemical lunar simulants.

**Table 1.** EDS elemental composition (wt%, normalized to 100%) of the source rocks: anorthosite (AN1-AN5), pyroxene (PYX6, PYX6A), and olivine (OLV8-OLV10). Each value was measured over a 200 × 200 μm area at 15 kV. The anorthite content of the plagioclase-bearing samples was $An_{68}$ for AN1, $An_{96}$ for AN2, $An_{54}$ for AN3, $An_{69}$ for AN4, and $An_{84}$ for AN5. AN2 is therefore the most calcic sample, consistent with its XRF composition ($An_{98}$-$An_{100}$). The pyroxene samples (PYX6, PYX6A) are rich in Mg, Si, and Ca, contain moderate Fe and minor Al, and have no detectable Na, which is consistent with Ca-Mg-Fe (high-Ca) pyroxene. The olivine samples (OLV8-OLV10) consist

mainly of Mg, Si, and Fe and contain essentially no Al, Ca, or Na, which is consistent with Mg-rich forsteritic olivine. OLV9 has the highest Fe content (10.89 wt%).

| Elemental Composition Wt% | AN1 | AN2 | AN3 | AN4 | AN5 |
| --- | --- | --- | --- | --- | --- |
| **O** | 53.73 | 47.46 | 52.83 | 57.87 | 53.48 |
| **Al** | 13.46 | 17.21 | 14.17 | 14.61 | 16.51 |
| **Si** | 19.88 | 17.87 | 21.56 | 16.76 | 18.59 |
| **Ca** | 8.39 | 17.06 | 7.59 | 8.49 | 10.28 |
| **Na** | 2.28 | 0.404 | 3.74 | 2.15 | 1.14 |
| **Mg** | 1.24 | 0.00 | 0.10 | 0.11 | 0.00 |
| **Fe** | 1.04 | 0.00 | 0.00 | 0.00 | 0.00 |

| Elemental Composition Wt% | PYX6 | PYX6A | OLV 8 | OLV9 | OLV 10 |
| --- | --- | --- | --- | --- | --- |
| **O** | 52.00 | 52.46 | 51.99 | 47.14 | 54.3 |
| **Al** | 0.92 | 3.13 | 0.000 | 0.000 | 0 |
| **Si** | 19.22 | 21.21 | 15.45 | 16.49 | 14.5 |
| **Ca** | 8.53 | 7.31 | 0.102 | 0.000 | 0.3 |
| **Na** | 0.00 | 0.00 | 0.000 | 0.000 | 0 |
| **Mg** | 14.08 | 10.24 | 25.17 | 25.45 | 25.3 |
| **Fe** | 5.24 | 5.12 | 7.26 | 10.89 | 5.6 |

**Table 2.** XRF major-oxide composition (wt%) of the source rocks. The anorthosites (AN1-AN5) are rich in $Al_2O_3$ and CaO and poor in MgO and FeO. AN2 contains no detectable $Na_2O$, indicating that its plagioclase is near-pure anorthite (about $An_{96-100}$). PYX6 has a Ca-rich diopsidic clinopyroxene composition, and PYX6A an Al-rich, aluminian

augitic composition. The olivine samples (OLV8-OLV10) are uniformly magnesian ($Fo_{86-87}$), comparable to olivine in lunar Mg-suite rocks.

| **Elemental Major Oxide (wt%)** | **An1** | **AN2** | **AN3** | **AN4** | **AN5** | **PYX** | **PYX6A** | **OLV8** | **OLV 9** | **OLV10** |
|---|---|---|---|---|---|---|---|---|---|---|
| $SiO_2$ | 51.16 | 46.81 | 49.11 | 47.60 | 46.93 | 53.34 | 55.10 | 41.58 | 42.10 | 43.01 |
| $TiO_2$ | 0.08 | 0.01 | 0.09 | 0.01 | 0.01 | 0.14 | 0.31 | 0.00 | 0.00 | 0.02 |
| $Al_2O_3$ | 23.27 | 31.51 | 20.55 | 29.80 | 29.72 | 2.73 | 7.16 | 0.31 | 0.31 | 0.55 |
| **FeO** | 2.09 | 0.34 | 2.03 | 0.57 | 0.70 | 4.13 | 7.50 | 12.35 | 11.34 | 11.12 |
| **MnO** | 0.04 | 0.10 | 0.05 | 0.01 | 0.01 | 0.18 | 0.11 | 0.23 | 0.21 | 0.21 |
| **MgO** | 2.33 | 0.74 | 1.28 | 0.50 | 0.60 | 17.41 | 15.37 | 44.75 | 43.94 | 43.01 |
| **CaO** | 17.66 | 20.31 | 23.35 | 18.50 | 18.81 | 21.54 | 13.95 | 0.22 | 1.57 | 1.54 |
| $Na_2O$ | 2.77 | 0.00 | 2.60 | 2.54 | 2.65 | 0.00 | 0.00 | 0.00 | 0.00 | 0.00 |
| **K2O** | 0.00 | 0.18 | 0.00 | 0.03 | 0.05 | 0.00 | 0.00 | 0.00 | 0.00 | 0.00 |
| $P_2O_5$ | 0.00 | 0.00 | 0.00 | 0.00 | 0.00 | 0.00 | 0.00 | 0.00 | 0.00 | 0.00 |
| $ZrO_2$ | 0.59 | 0.54 | 0.94 | 0.44 | 0.50 | 0.53 | 0.52 | 0.57 | 0.54 | 0.55 |

*Note.* Total iron expressed as FeO, calculated from $Fe_2O_3$ ; minor $ZrO_2$ (0.44–0.94 wt%) reflects abrasion from grinding analytical aliquots in a zirconia mortar and pestle.

## 3.3 Emirates Lunar Simulant Preparation

The Emirates Lunar Simulant (ELS) is an anorthosite-based simulant developed for lunar highland (ELS-H) and south polar regolith (ELS-S) using rocks collected from the UAE section of the Semail Ophiolite (Figure 5). The primary geochemical simulant was prepared using anorthosite sample AN2, while other anorthosite samples will be used to develop geotechnical engineering-grade simulants. We have also evaluated naturally proportioned mixtures of layered gabbroic anorthosite (Supporting Information Section 1.1) and gabbroic norite, which we consider basic bulk-rock analogue simulants.

A total of 1,000 g of highland-based simulant (ELS-H) was prepared based on Apollo 16 lunar regolith 64501 (<1 mm split). The primary mineralogical components were mixed according to the grain-size distribution of Apollo 16 regolith 64500/64501 (Houck, 1982; Graf, 1993). The particle sizes were divided into three groups: <150 µm, accounting for 60.32 wt.% (603.2 g); 150-500 µm, accounting for 25.42 wt.% (254.2 g); and 500-4,000 µm, accounting for 13.26 wt.% (132.6 g). The remaining ~1 wt.% (10.0-10.66 g) was reserved for geochemical adjustments based on elemental composition data. The mineralogical mixture consisted of 816.6 g (81.66 wt.%) of plagioclase-rich anorthosite (AN2), 93.69 g (9.37 wt.%) of pyroxene (PYX6), 50.69 g (5.07 wt.%) of basalt (Ba), and 28.36 g (2.84 wt.%) of olivine (OLV8).

On the other hand, we prepared 100 g of south polar Emirates Lunar Simulant (ELS-SV1), maintaining an average grain-size distribution, while the mineralogical composition was formulated based on the Chandrayaan-3 rover APXS elemental data (Vadawale et al., 2024). This is our primary version of ELS-S. The grain-size distribution of the simulant was maintained at 55% fine-grained particles and 45% medium- and coarse-grained particles. The resulting simulant consisted of ~71 wt.% anorthosite, 9 wt.% pyroxene, 18-19 wt.% olivine, and 2 wt.% ilmenite. We added a higher ilmenite content to compensate for the slightly lower Fe content in the terrestrial pyroxene and olivine. The second version of the south polar simulant (ELS-SV2) utilized 9 wt.% basalt, 2 wt.% pyroxene, 4 wt.% olivine, and a higher plagioclase proportion of 85 wt.% anorthosite, with a similar grain-size distribution. The mineral components of the ELS simulants were homogeneously mixed using a ball-mill jar (without grinding). The prepared simulants were heated at 50 °C for 6 h to remove moisture and subsequently exposed to UV radiation for 3 h to reduce organic contamination. The samples were also subjected to cryogenic conditions to reduce potential biological contamination. Following these treatments, the simulants were dried. A representative ~50 g subsample of ELS-H was then sieved using a manual sieve set, and the resulting particle-size distribution data were plotted. Additionally, 25 g of material was collected for PXRD, XRF, FTIR, VIS-NIR, and C-Therm thermal conductivity analyses to evaluate the characteristics of the simulants. The results are presented and compared with other lunar simulants and lunar samples.

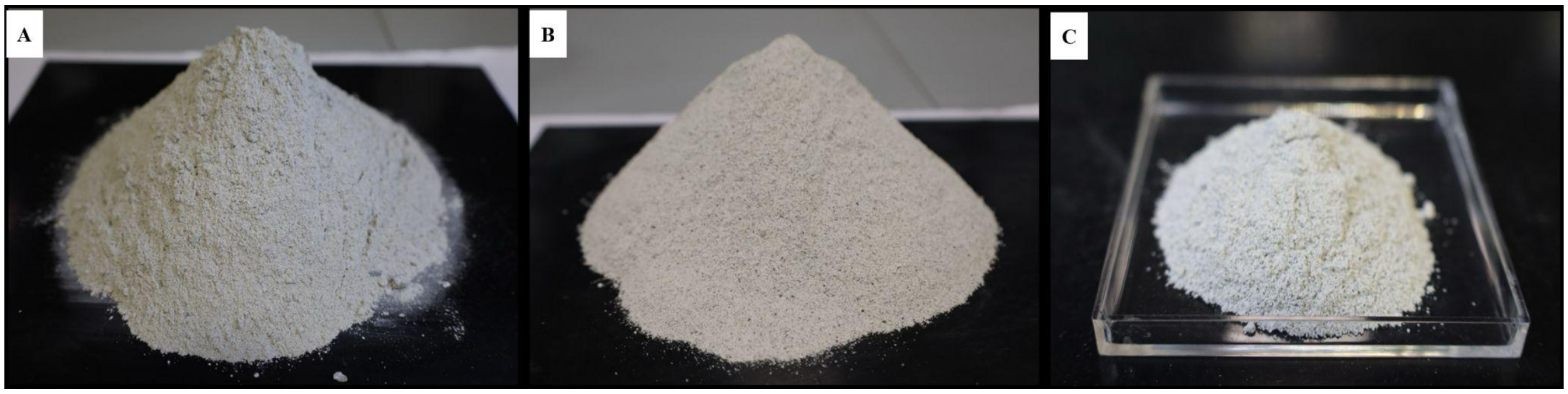

**Figure 5.** Different versions of the Emirates Lunar Simulant. (A) Emirates Lunar Simulant for the lunar highlands (ELS-H) exhibits a slightly greenish-gray color due to the presence of basalt and pyroxene. (B) Emirates Lunar Simulant for the lunar south pole, Version 1 (ELS-SV1), exhibits a slightly yellowish-gray color due to the presence of olivine, pyroxene, and ilmenite. (C) Emirates Lunar Simulant for the lunar south pole, Version 2 (ELS-SV2), exhibits a lighter grayish-white color than Version 1 due to its lower mafic content and higher proportion of anorthosite (85 wt%).

### 3.4 ELS Particle Size Distribution

We investigated Apollo lunar regolith sample data obtained from Lunar and Planetary Institute (LPI) datasets and Apollo 16 granulometric catalogs (Houck, 1982; Graf, 1993). The grain-size distributions of Apollo 16 regolith samples were examined and plotted (Figure 6). Based on our investigation, samples 60050, 60500, 61220, and 64500/64501 were identified as mature regolith samples collected from specific lunar locations, making them suitable references for lunar regolith simulant preparation. Among these samples, two were considered for the preparation of the Emirates Lunar Simulant-Highland (ELS-H). Sample 64500 (splits 64500,4 and 64500,6, represented in yellow in the grain-size distribution plot; parent bulk regolith of <1 mm geochemical split 64501) was selected as the primary reference for simulant preparation, together with its mineralogical composition data. This sample contains a broad range of particle sizes, including ~13 wt% coarse grains that are important for reproducing the geotechnical properties of lunar regolith. Additionally, approximately 60% of its particle-size distribution consists of fine and ultrafine particles, which was one of the primary reasons for selecting this sample.

A 1 kg batch of the simulant was mixed, and a ~50 g (50.8 g) representative subsample was sieved again; the resulting particle-size distribution is shown by the red line (Figure 6). The distribution falls well within the range of Apollo lunar regolith samples, although it is slightly coarser than reference sample 64500. This deviation comes mainly from the coarser grains, which slightly lower the cumulative percent passing, and from differences between the sieve set used here and the one used to characterize the reference sample. The distribution nonetheless remains within the envelope of lunar highland regolith. The largest discrepancy is near the 90 µm sieve, where the percent passing is lower than expected because the subsample contains a higher proportion of coarse particles. When a 50 g subsample is drawn from a 1 kg batch, there is a higher probability that it will contain coarse grains, which shifts the measured distribution. We therefore expect larger-scale production and riffle splitting to reduce this deviation.

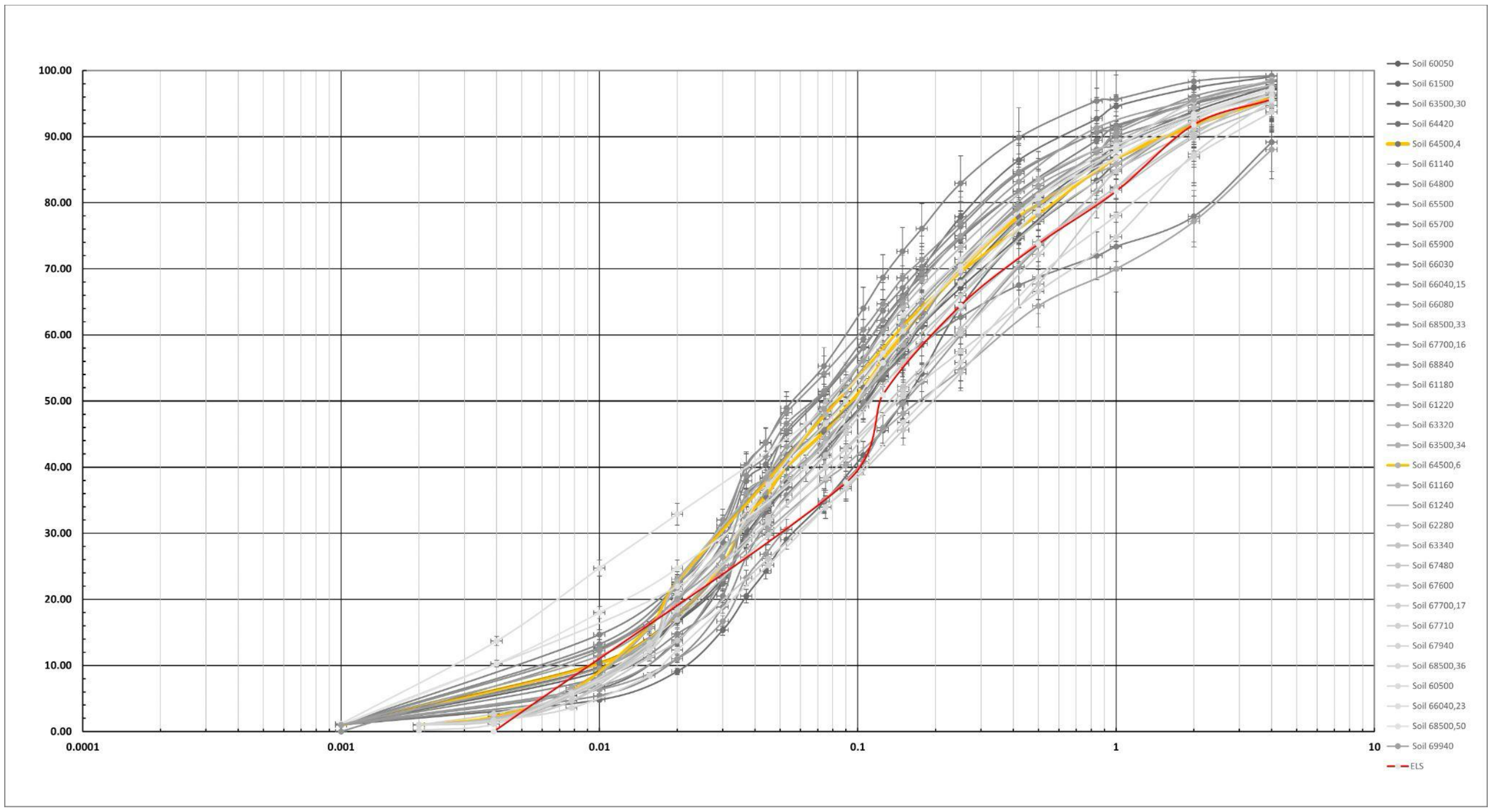

**Figure 6.** Comparison of the cumulative particle-size distributions (particle diameter in mm vs. cumulative percent passing) of the Emirates Lunar Simulant (ELS-H) and Apollo lunar regolith samples. The cumulative particle-size distribution of ELS-H is shown in red, compared with representative Apollo 16 highland regolith samples shown in gray. Apollo regolith 64501 is highlighted in yellow as the reference sample. The particle-size distribution of ELS-H falls within the range of Apollo 16 lunar regolith; for the 1 kg simulant mixture, the grain-size fractions were mixed in the proportions of the reference lunar regolith.

## 3.5 ELS Geochemistry

The Emirates Lunar Simulants were characterized using X-ray fluorescence (XRF), and their geochemical compositions were compared with Apollo 16 lunar regolith sample 64501 (Haskin et al., 1973), the Apollo 16 regolith average, and Chandrayaan-3 mission data (Vadawale et al., 2024), as presented in Table 3. The silica content of lunar anorthosite rocks is relatively low, comparable to that of mafic rocks. Lunar ferroan anorthosites are generally depleted in sodium and potassium, reflecting the low abundance of the albite component and the dominance of calcium-rich anorthite in the plagioclase solid-solution series. This high anorthite content contributes to the relatively low $SiO_2$ concentration in lunar anorthosites. Therefore, identifying and utilizing high-purity terrestrial anorthosite is an important approach for producing lunar simulants with improved geochemical fidelity. To evaluate these geochemical similarities, $SiO_2$-based variation diagrams were constructed by plotting $SiO_2$ (wt%) along the x-axis against other major oxides (wt%) along the y-axis (Figure 7). These plots capture the compositional trends of high-purity anorthosite-based simulants and their geochemical similarities to returned lunar materials and existing lunar highland simulants.

### 3.5.1 Geochemical Characterization of Emirates Lunar Highland Simulant (ELS-H)

The Emirates Lunar Simulant for the lunar highlands (ELS-H) has a $SiO_2$ content of 46.2 wt%, within about 1 wt% of the Apollo 16 highland regolith average (45.18 wt%; Table 3). On every $SiO_2$ variation diagram (Figure 7), it plots close to the Apollo 16 field. The dashed arrows show how the composition shifted from the UAE anorthosite end-member (AN2) toward the Apollo 16 cluster as the mafic components were added (Figure 7). Most other highland simulants plot at higher $SiO_2$ (about 47-52 wt%), well to the right of the Apollo 16 field. These include NU-LHT, LHS-2E, OB-1, MLS-2, Lumina, GreenSpar, Stillwater An, TUBS-T, and LRS-M. ELS-H is among the closest matches to lunar highland regolith in bulk silica. The simulant is strongly feldspathic: its $Al_2O_3$ content (25.4 wt%) is within ~1.2 wt% of the Apollo 16 regolith average (26.63 wt%), while its CaO content (18.8 wt%) is slightly higher than in Apollo 16 regolith (15.58-16.6 wt%), reflecting the dominance of calcic plagioclase from the UAE anorthosite (AN2; 31.51 wt% $Al_2O_3$, 20.31 wt% CaO). Anorthosite-based simulants such as NAO-1 and LHS-1 show a similar calcic signature, placing ELS-H well within the range of high-fidelity simulants. Moreover, ELS-H has a clear advantage over most other simulants in $Na_2O$. Most terrestrial simulants contain about 1.5-4 wt% $Na_2O$ because terrestrial plagioclase is more sodic (Na-rich). The $Na_2O$ content of ELS-H was below detection, much closer to the near-pure anorthite of lunar plagioclase. MgO (5.86 wt%) closely matches the Apollo 16 average (5.93 wt%) and exceeds sample 64501 (4.27 wt%), whereas FeO (2.37 wt%) is lower than Apollo 16 values (4.16-5.37 wt%), consistent with the magnesian compositions of the added pyroxene (~9%), olivine (~3%), and basalt (~5%). Most other anorthosite-based simulants also share this FeO deficit; only NU-LHT and OB-1 reach Apollo-like MgO, and OB-1 overshoots in FeO (about 11-13 wt%). $TiO_2$ (0.269 wt%) is about half the Apollo 16 average (0.55 wt%) but closely matches the Chandrayaan-3 APXS value (0.282 ± 0.056 wt%) and sits within the 0-0.5 wt% range of most other simulants. Overall, ELS-H matches Apollo 16 regolith as well as or better than most existing highland simulants in $SiO_2$, MgO, and $Na_2O$, and reproduces the plagioclase-dominated chemistry of the lunar highlands. Like most anorthosite-based simulants, its main limitation is low FeO; adding a small Fe-Ti oxide fraction would correct this and slightly lower the excess CaO.

The geochemical variation diagrams further illustrate the close compositional agreement between ELS-H and Apollo 16 lunar regolith, with arrows indicating the direction and magnitude of the compositional shift from AN2. The proximity of ELS-H to the Apollo regolith composition highlights the effectiveness of the adopted simulant preparation method in reproducing the major-element geochemistry of lunar highland regolith. These findings demonstrate that the Emirates Lunar Simulant has high geochemical fidelity relative to the selected lunar reference material and considerable potential for applications in geochemical investigations and lunar regolith-based experimental research.

### 3.5.2 Geochemistry of Emirates Lunar South Pole Simulant (ELS-S)

The south pole simulant was produced in two versions that record different compositional targets. ELS-SV1 contains 45.1 wt% $SiO_2$, essentially identical to Apollo 16 regolith and within the uncertainty of the Chandrayaan-3 APXS measurement (43.3 ± 2.03 wt%; Vadawale et al., 2024). On the $SiO_2$ variation diagrams, ELS-SV1 and ELS-SV2 (45.1-45.7 wt% $SiO_2$) plot inside or at the edge of the Apollo 16 field. This sets them apart from the bulk of existing simulants, which cluster at 47-52 wt% $SiO_2$. In ELS-SV1, $Al_2O_3$ (25.8 wt%) and CaO (14.8 wt%) fall within the APXS values for the south polar highland surface (26.1 ± 1.41 and 14.8 ± 0.78 wt%), and it plots in the lunar cluster on both diagrams. Most other simulants are displaced from the cluster: pure-anorthosite ones toward higher $Al_2O_3$ and CaO, and OB-1 toward lower $Al_2O_3$. MgO (9.33 wt%) is slightly above the APXS value (8.1 ± 0.59 wt%), reflecting the 18-19% olivine. On the MgO-$SiO_2$ diagram, ELS-SV1 is one of the few simulants with high MgO, comparable only to NU-LHT (about 6-9.5 wt%). Nearly all other simulants contain less than 2 wt% MgO, which makes ELS-SV1 a better analogue for the more magnesian, noritic-to-troctolitic south polar terrain. FeO (3.67 wt%) is still below the APXS value (6.3 ± 0.32 wt%), reflecting the magnesium-rich ophiolitic olivine. Even so, it is higher than in most anorthosite-based simulants (<2 wt%). $TiO_2$ (0.42 wt%) falls between the Apollo 16 and Chandrayaan-3 values, and $K_2O$ (0.053 wt%) is close to the APXS measurement (0.046 ± 0.007 wt%). $Na_2O$ was below detection, which, as with ELS-H, is more lunar-like than the sodic compositions of most terrestrial simulants. ELS-SV2 is far more feldspathic, with 85% plagioclase. It has higher $Al_2O_3$ (30.4 wt%) and CaO (19.4 wt%), and much lower MgO (1.11 wt%), FeO (1.24 wt%), and $TiO_2$ (0.105 wt%). These values place it in the same compositional field as the anorthosite-based simulants Stillwater An, Lumina, and MLS-2, rather than with the lunar data. Its $Na_2O$ (1.57 wt%) is about six times the APXS value and close to NU-LHT; it probably comes from the 9% basalt component, and the variation diagram marks the shift ELS-SV2 would need to return to the lunar field. ELS-SV1 is therefore both the closer analogue for the Chandrayaan-3 landing site and one of the few simulants in the comparison that matches the south polar data within uncertainty for $SiO_2$, $Al_2O_3$, CaO, and $K_2O$. ELS-SV2 represents a more anorthositic end-member that is chemically similar to existing terrestrial anorthosite simulants.

A detailed comparison between the natural rock mixtures and the corresponding simulants, highlighting their compositional similarities and differences, is provided in Supporting Information Section 1.1.

**Table 3.** Major-oxide composition (wt%) of the Emirates Lunar Simulants compared with lunar reference data and the natural layered anorthosite mixture: Apollo 16 highland regolith 64501 (Haskin et al., 1973), the average Apollo 16 highland regolith, the layered anorthosite simulant (LAn mixture), and Chandrayaan-3 APXS measurements from the lunar south polar region (Vadawale et al., 2024). ELS-H matches Apollo 16 highland regolith closely in $SiO_2$, $Al_2O_3$, and MgO, though it has more CaO and less FeO. ELS-SV1 reproduces the Chandrayaan-3 south polar composition, matching it in $SiO_2$, $Al_2O_3$, and CaO (14.8 wt%) and coming close in MgO. ELS-SV2 is a more feldspathic variant (30.4 wt% $Al_2O_3$, 19.4 wt% CaO, low FeO and MgO), closer to a pure anorthosite end-member. All Emirates simulants contain less FeO than the lunar samples. The layered anorthosite (LAn mixture) simulant is detailed in Supporting Information Section 1.1.

| Major oxides Wt% | Apollo 16 highland 64501 (Haskin 1973) | Apollo 16 highland soil Ave | Emirates Lunar Highland Simulant (ELS-H) | Layer anorthosite simulant (LAn mixture) | Chandrayaan-3 APXS data (Vadawale, S . V et al., 2024) | Emirates Lunar South Pole Simulant (ELS-S) | Emirates Lunar South Pole Simulant (ELS-S)-V2 |
| --- | --- | --- | --- | --- | --- | --- | --- |
| **$SiO_2$** | 45.2 | 45.182 | 46.2 | 49.29 | 43.3 ± 2.03 | 45.1 | 45.7 |
| **$TiO_2$** | 0.53 | 0.551 | 0.269 | 0.20 | 0.282 ± 0.056 | 0.42 | 0.105 |
| **$Al_2O_3$** | 27.4 | 26.629 | 25.4 | 18.22 | 26.1 ± 1.41 | 25.8 | 30.4 |
| **FeO** | 4.16 | 5.365 | 2.37 | 4.34 | 6.3 ± 0.32 | 3.668 | 1.241 |
| **MnO** | 0.057 | 0.069 | 0.0724 | 0.10 | 0.095 ± 0.013 | 0.0801 | 0.0254 |
| **MgO** | 4.27 | 5.926 | 5.86 | 3.97 | 8.1 ± 0.59 | 9.33 | 1.11 |
| **CaO** | 16.6 | 15.576 | 18.8 | 21.15 | 14.8 ± 0.78 | 14.8 | 19.4 |
| **$Na_2O$** | 0.47 | 0.463 | ND | 2.73 | 0.264 ± 0.056 | ND | 1.57 |
| **$K_2O$** | 0.111 | 0.118 | 0.0519 | ND | 0.046 ± 0.007 | 0.0529 | 0.137 |
| **$P_2O_5$** | NR | 0.122 | ND | ND | NR | 0.0958 | 0.123 |

*Note.* Total iron expressed as FeO and calculated from $Fe_2O_3$ (LAn Mixture values reconciled with normalized FeO-converted Table S1); ND = not detected; NR = not reported.

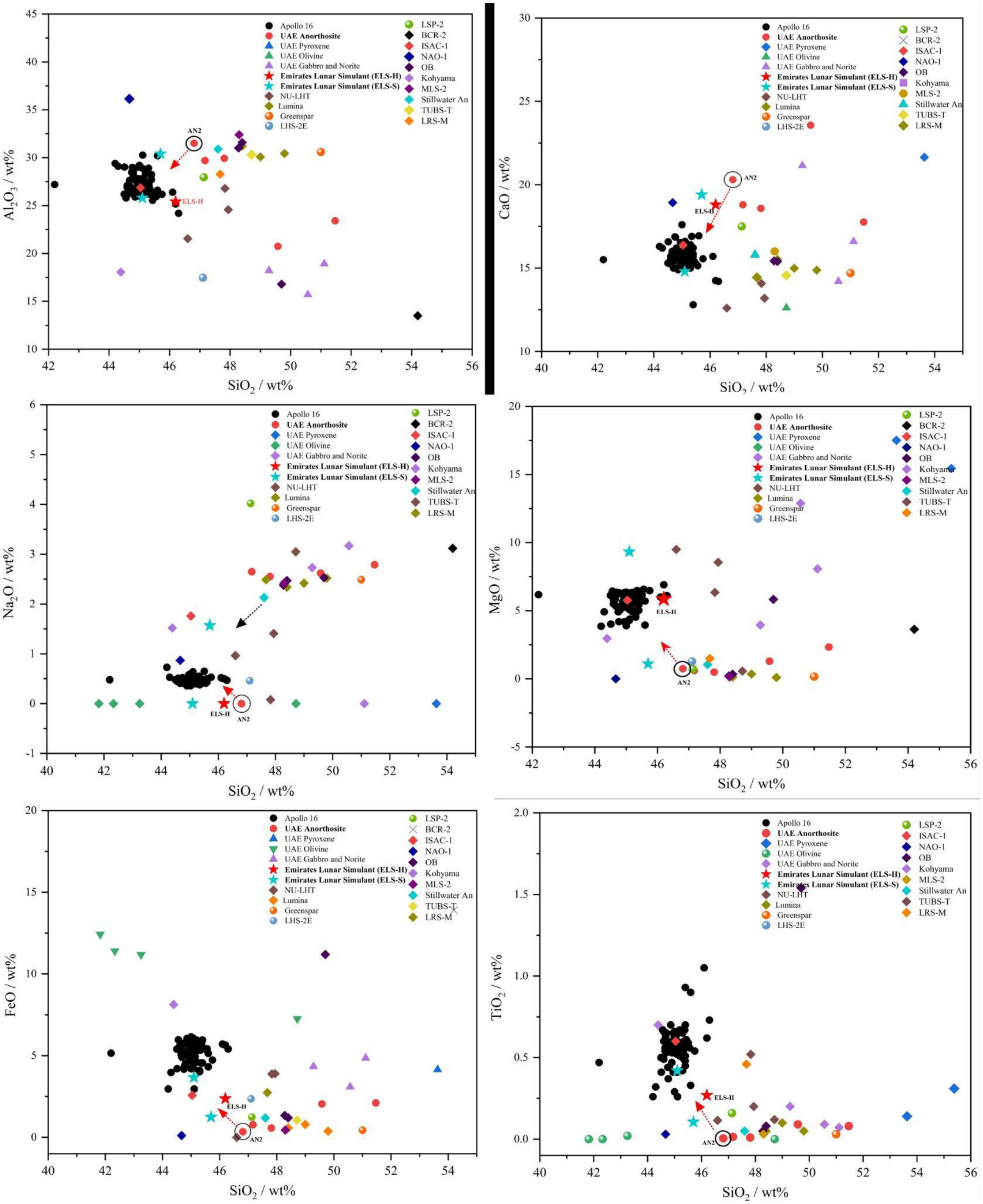

**Figure 7.** $SiO_2$ variation diagrams for $Al_2O_3$, CaO, $Na_2O$, MgO, FeO, and $TiO_2$ (wt%) comparing ELS-H and ELS-S with Apollo 16 highland regolith samples, the UAE source rocks, and other lunar highland simulants. ELS compositions fall within or near the Apollo 16 field, with lower $Na_2O$ than most terrestrial simulants. FeO and $TiO_2$ are slightly below the Apollo 16 range.

### 3.6 VIS-NIR Reflectance Spectra

Vis-NIR reflectance spectra were collected for 14 individual rock and mineral samples and three lunar simulant samples. The results are presented in Figures 8 and 9, illustrating the individual rock spectra (Figure 8) and spectral variations among the Emirates Lunar Simulants and analogue rocks (Figure 9). The complete spectral dataset and comparison are provided in Supporting Information Section 2 (Figure S2). The figures illustrate the reflectance spectra of AN2 and AN4, which exhibit relatively flat spectral profiles with a characteristic weak absorption feature near 1250 nm. Although pure feldspars are generally considered to exhibit weak or absent absorption features in the VIS-NIR, plagioclase feldspar exhibits a characteristic absorption near 1250 nm (1.25 μm), attributed to trace $Fe^{2+}$ substitution within its crystal structure (Vannier et al., 2026). The remaining anorthosite samples contain minor pyroxene within their mineral matrices, resulting in mixed spectral signatures, as illustrated in Supporting Information Figure S2. These observations are consistent with the mineralogical characterization results.

Two distinct pyroxenite samples, dominated by mixtures of orthopyroxene and clinopyroxene, were investigated. PXRD results indicate that both samples contain mixed pyroxene phases, although their dominant mineral phases are reflected in their respective spectral signatures. PYX6 is dominated by high-calcium clinopyroxene, whereas PYX6A is composed of clinopyroxene with additional orthopyroxene phases. Both samples exhibit composite absorption features associated with their mixed mineralogical compositions. Orthopyroxene (OPX), commonly classified as low-calcium pyroxene (LCP), typically exhibits a relatively narrow and symmetrical absorption band centered near 900 nm (0.9 μm). However, PYX6A exhibits a broad, relatively flat absorption feature centered near 900-1000 nm (Vannier et al., 2026), reflecting overlapping contributions from multiple pyroxene phases. In contrast, clinopyroxene (CPX) commonly exhibits a characteristic absorption feature near 1050 nm (1.05 μm), which is clearly observed in PYX6, consistent with its diopside- and Ca-augite-rich mineralogical composition.

Olivine exhibits a complex absorption feature centered between approximately 1000 and 1100 nm (1.0-1.1 μm), resulting from the combination of three overlapping absorption bands centered near 850, 1050, and 1150 nm (Horgan et al., 2014; Vannier et al., 2026). In the present study, the relatively Fe-rich olivine samples exhibit a broad absorption feature extending from 1000 to 1100 nm, with contributions from all three characteristic absorption components. These spectral characteristics reflect variations in the forsterite-fayalite composition, consistent with the EDS and XRF results. In contrast, the other olivine samples exhibit a well-defined absorption feature near 1050-1100 nm, reflecting the spectral characteristics of olivine-rich dunite from the Semail Ophiolite.

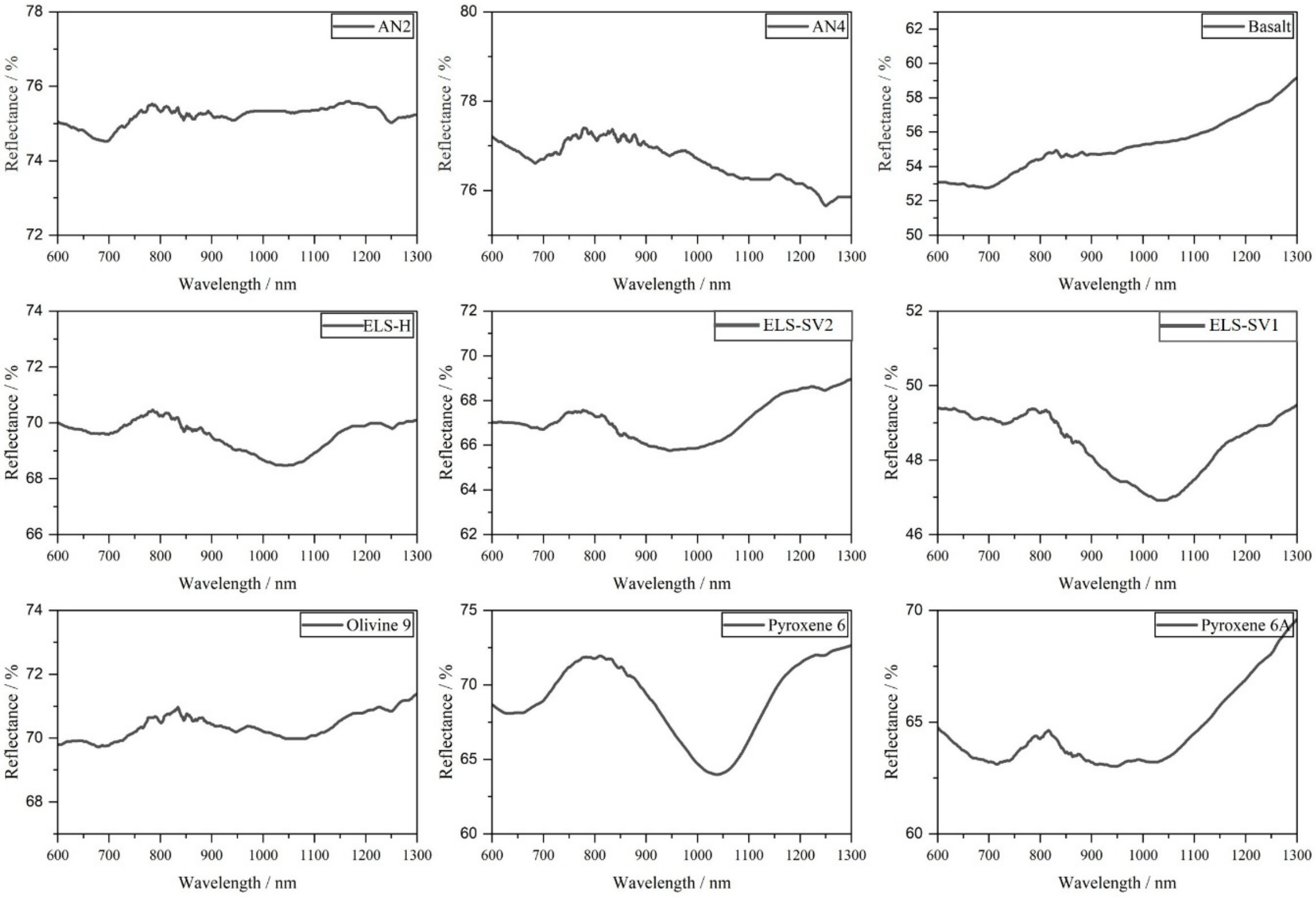

**Figure 8.** Vis-NIR reflectance spectra (600–1300 nm) of the source rocks and Emirates Lunar Simulants. The anorthosites (AN2, AN4) are bright and nearly featureless, with a weak plagioclase band near 1250 nm. Pyroxene 6 shows a strong 1 µm band at ~1040 nm. The simulants show 1 µm mafic absorptions that deepen in the more mafic south polar formulation in step with mafic and ilmenite content.

The Vis-NIR spectra of the terrestrial basalt, gabbro, and norite are shown in Figure 9. All three rocks display a broad $Fe^{2+}$ absorption band attributed to pyroxene. The norite shows the strongest absorption, centered at 945 nm, consistent with Ca-poor orthopyroxene. The gabbro shows a weaker band at 1030 nm, indicating a greater contribution from high-Ca clinopyroxene and/or olivine, together with a weak feature near 690 nm. The basalt is the darkest rock sample (~54–56% reflectance in $BaSO_4$ dilution) and has the most subdued spectrum, with weak features near 710 and 940 nm. In comparison, the simulants show band centers (950-1040 nm) within the range of these rocks and spectral contrast closer to that of the basalt and gabbro than the norite.

For the preparation of the Emirates Lunar Simulants (Figure 9), olivine sample OLV8 was utilized, and its characteristic absorption features are reflected in the resulting simulant spectra. In particular, the primary south polar simulant (ELS-SV1), prepared with 18-19 wt% olivine and 2 wt% ilmenite, exhibits lower overall reflectance (~42-49%) and a deeper mafic absorption band near 1030 nm, whereas the more feldspathic variant (ELS-SV2; 85 wt% anorthosite) remains brighter (~64-69%) with a shallower band near 950 nm. In addition to mineralogical composition, grain size plays an important role in controlling the spectral characteristics of ferrous minerals, because larger particles generally produce deeper absorption bands due to increased optical path lengths.

Across all of our UV-Vis-NIR spectra above 1300 nm, we observed a minor absorption feature at 1380 nm, close to the 1400 nm water absorption band (alongside minor spectrometer detector/grating steps near 700 and 830 nm). This 1380 nm feature likely reflects laboratory humidity adsorbed onto the ultrafine-grained barium sulfate matrix and sample powders. To verify whether structural hydration was present, we checked the FTIR spectra for the O-H stretching band. We were also careful during field sampling: although the host anorthosite across an outcrop is compositionally uniform, sections close to joints and fractures are locally altered into fine veins containing hydrous hydrothermal minerals, so we manually sorted fresh interior rock fragments in the field.

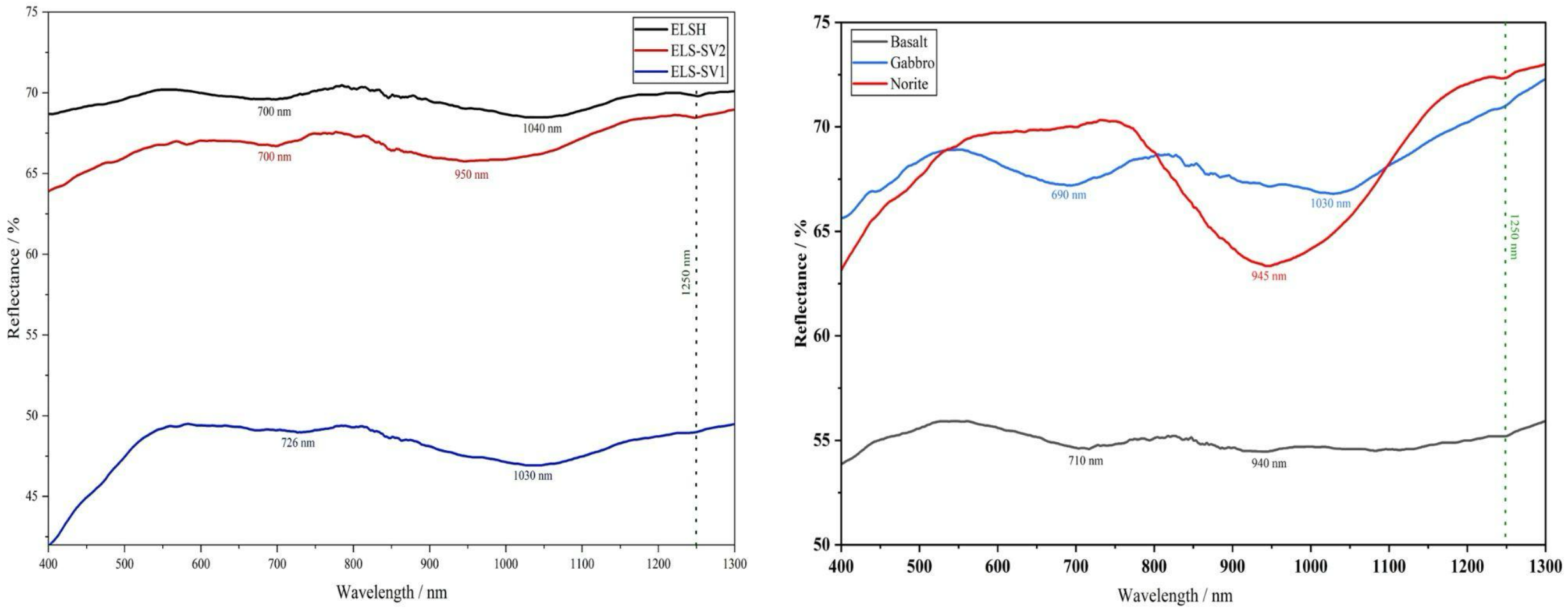

**Figure 9.** Vis-NIR reflectance spectra (400-1300 nm) of (left) ELS-H, ELS-SV1, and ELS-SV2 and (right) basalt, gabbro, and norite reference rocks. The feldspathic ELS-H and ELS-SV2 are bright (~64-70%), and the more mafic ELS-SV1 is darker (~42-49%). All three simulants show a 1 μm mafic band (~1040, ~1030, and ~950 nm). The vertical dotted line marks the 1250 nm plagioclase band.

### 3.7 FTIR Reflectance Spectra

Mid-infrared reflectance spectra of the powdered mineral samples were collected over the 4000-400 $cm^{-1}$ range using Fourier-transform infrared (FTIR) spectroscopy. The same method was used to characterize the reference rocks and the spectral signatures of the final Emirates Lunar Simulants; the full spectra are provided in the repository (Krishnamoorthi et al., 2026). Figure 10 shows an enlarged view of the diagnostic 800-400 $cm^{-1}$ region. In this region, the bands at 468, 484, 537, and 664 $cm^{-1}$ are attributed to O-Si-O bending and Ca-O lattice modes. The bands at 568, 583, 601, and 621 $cm^{-1}$ arise from O-Si(Al)-O bending, and those at 726 and 757 $cm^{-1}$ are assigned to Si-Si(Al) and Si-Si stretching modes, respectively (while the strongest Si-O stretching band occurs near 1137 $cm^{-1}$ in the full mid-infrared scans).

Five anorthosite samples (AN1-AN5) were analyzed (Figure 10A). Sample AN2 shows the sharpest, best-defined bands, consistent with high-purity anorthite. Samples AN4 and AN5 have similar spectral features, while AN1 and AN3 resemble each other and show broadened features with additional Mg-O contributions. These groupings are consistent with the XRF results, supporting the selection of sample AN2 to prepare the simulants. The Emirates Lunar Simulants show the characteristic anorthite bands, along with weaker features from pyroxene and olivine; these minor phases are largely masked by the dominant anorthite contribution, which makes up ~71-85 wt% of the simulants.

Among the terrestrial rocks (Figure 10C), the norite and gabbro show features at similar positions, with additional bands at 425, 439, 505, and 684 $cm^{-1}$ in the gabbro attributed to mafic silicates, whereas the basalt shows a largely subdued spectrum. The simulants ELS-H and ELS-SV1 reproduce all the main anorthite bands (468, 484, 537, 568, 601, 621, 664, 726, and 757 $cm^{-1}$; Figure 10B), indicating a plagioclase-dominated signature, while ELS-SV2 shows weaker, less well-defined features. A key aim of the FTIR analysis was to check for O-H stretching bands near 3450 $cm^{-1}$ as an indicator of anorthosite purity (Figure 10D). Because parts of the Semail Ophiolite have undergone hydrothermal alteration and prehnite has formed in some anorthosite sections, screening for hydrous phases was essential. Neither the sorted anorthosite samples nor the prepared ELS simulants show an O-H stretching band, confirming that field sampling targeted unaltered sections suitable for simulant production.

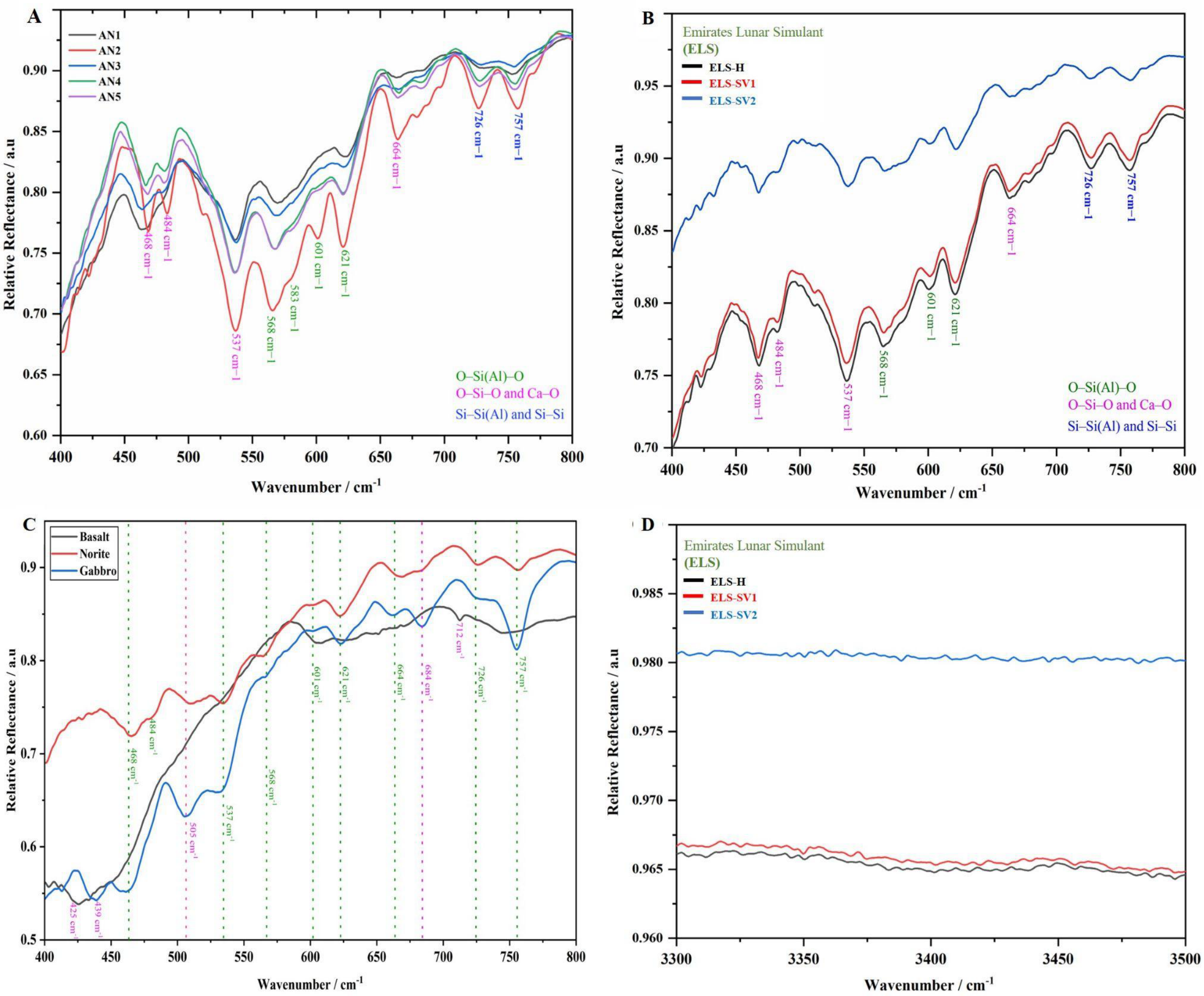

**Figure 10.** FTIR reflectance spectra of the anorthosite samples, reference rocks, and Emirates Lunar Simulants. (A, B) The 400-800 $cm^{-1}$ region for (A) AN1-AN5 and (B) ELS-H, ELS-SV1, and ELS-SV2 shows the characteristic plagioclase lattice bands: O-Si-O bending and Ca-O vibrations at 468, 484, 537, and 664 $cm^{-1}$, O-Si(Al)-O bending at 568, 583, 601, and 621 $cm^{-1}$, and Si-Si(Al) and Si-Si stretching at 726 and 757 $cm^{-1}$. AN2 has the sharpest and deepest bands, consistent with its near-pure, well-ordered anorthite composition ($An_{96}$ - $An_{100}$), whereas the more sodic samples have broader, weaker features. (C) FTIR reflectance spectra (400-800 $cm^{-1}$) of the basalt, norite, and gabbro reference samples; vertical dotted lines mark the band positions identified in AN2. The three reference rocks share several bands, with distinct features arising from differences in their Mg-silicate mineral proportions. (D) FTIR spectra of ELS-H, ELS-SV1, and ELS-SV2 across the 3300-3500 $cm^{-1}$ region show no O-H stretching band, confirming that the simulants are free of hydrous minerals and adsorbed water.

## 3.8 Thermal Conductivity

The thermal conductivity of the powder samples was measured with a C-Therm TCi analyzer using the H292 sensor, which is based on the modified transient plane source (MTPS) technique. The data have been provided in the repository (Krishnamoorthi et al., 2026). In the present study, the pulverized UAE anorthosite (AN2) sample showed a thermal conductivity of 0.11 $W·m^{-1}·K^{-1}$ (effusivity 342 $W·s^{1/2}·m^{-2}·K^{-1}$), whereas both the particle-size-graded highland (ELS-H) and south pole (ELS-SV1) Emirates Lunar Simulants showed 0.13 $W·m^{-1}·K^{-1}$ (effusivities of 398 and 383 $W·s^{1/2}·m^{-2}·K^{-1}$). The 0.02 $W·m^{-1}·K^{-1}$ increase reflects broader particle-size packing density together with the added Mg/Fe-rich minerals (pyroxene, olivine, and ilmenite). To validate and compare these results, commercially available LHS-1, LSP-2, and Exolith Lab anorthosite powders were also measured under identical conditions, yielding 0.13, 0.11, and 0.11 $W·m^{-1}·K^{-1}$ (effusivities of 384, 337, and 309 $W·s^{1/2}·m^{-2}·K^{-1}$), respectively. For comparison, the Chandrayaan-3 ChaSTE experiment at the lunar south pole reported thermal conductivities of 0.0115 ± 0.0008 to 0.0124 ± 0.0009 $W·m^{-1}·K^{-1}$ at a depth of 80 mm and temperatures of 303-305 K (Mathew et al., 2025). Chang'E-4 measurements in the far-side highlands indicated a surface thermal conductivity of 1.17-1.79 × $10^{-3}$ $W·m^{-1}·K^{-1}$ (mean 1.53 × $10^{-3}$ $W·m^{-1}·K^{-1}$), increasing to 8.48 × $10^{-3}$ $W·m^{-1}·K^{-1}$ at 1 m depth (Xiao et al., 2022). Apollo 15 and 17 in situ heat-flow experiments yielded 0.01-0.03 $W·m^{-1}·K^{-1}$ at depths of 0.35-2.34 m, while laboratory measurements on returned Apollo samples gave 0.01-0.05 $W·m^{-1}·K^{-1}$ (Grott et al., 2010). The bulk thermal conductivity of lunar simulant powders under vacuum has been reported as approximately 2-3 × $10^{-3}$ $W·m^{-1}·K^{-1}$ (Austen & Shafirovich, 2024). The values obtained in this study are one to two orders of magnitude higher than in situ lunar and vacuum-based laboratory measurements, primarily because our measurements were performed at room temperature (22.3-23.5 °C) and ambient atmospheric pressure, where gas conduction through the pore spaces dominates heat transfer in granular materials. The dependence of thermal conductivity on temperature under vacuum conditions will be investigated for various lunar simulants in future studies. Nevertheless, the data presented here provide a useful baseline reference for ambient testbeds, future simulations, and ISRU experiments involving the Emirates Lunar Simulant.

## 4. Summary and Conclusions

Apollo 17 commander Gene Cernan emphasized, “I think dust is probably one of our greatest inhibitors to a nominal operation on the moon. I think we can overcome other physiological or physical or mechanical problems except dust.” Recreating lunar regolith and dust using terrestrial materials represents a further step toward establishing a permanent lunar base.

Many lunar simulants have been developed worldwide, but most are designed to match geotechnical rather than geochemical properties. Anorthosite-based simulants are especially needed as future lunar bases target the anorthosite-rich south polar region. Here, we present the UAE section of the Semail Ophiolite as a new source of lunar analogue materials. From it, we developed the Emirates Lunar Simulant for the lunar highlands (ELS-H) and the south pole (ELS-S), and we evaluated the potential for producing customized simulants from local rocks and minerals. The main findings are summarized as follows:

1. Field investigations of the layered and younger gabbro units in the Fujairah, Hatta, Al Huwaylat, and Kalba regions identified relatively fresh anorthosite occurring as veins, lenses, and skarn-like bodies. Of the five anorthosite samples (AN1-AN5), AN2 is a near-pure anorthite ($An_{96\text{-}100}$)by XRF; 98.4% anorthite by PXRD) with negligible or undetectable bulk $Na_2O$, which is uncommon among terrestrial anorthosites. AN4 and AN5 are also suitable feedstocks (~$An_{80}$). The layered-gabbro samples AN1 and AN3 contain higher $SiO_2$ and $Na_2O$ along with pyroxene inclusions, so they are better suited to lower-grade or mechanical-based simulants.

2. The ultramafic and gabbroic sections provide the accessory lunar minerals. A Ca-rich clinopyroxene (PYX6) and a nearly monomineralic magnesian olivine from dunite (OLV8, ~$Fo_{86\text{-}87}$) were selected for simulant production. An alkaline basalt from the Dibba volcanic zone, with about 3.5 wt% $TiO_2$, was used as the basaltic component. Its secondary alteration minerals limit its mineralogical fidelity as a mare basalt analogue.

3. The natural bulk-rock analogues (layered gabbro, gabbroic norite, and LAn mixture; Supporting Information Table S1) are more siliceous ($SiO_2$ 49.30-51.1 wt%), less aluminous ($Al_2O_3$ 15.7-18.9 wt%), and, in most cases, richer in $Na_2O$ (up to 3.17 wt%) than the average Apollo 16 highland regolith. These differences come from terrestrial sodic plagioclase and cannot be corrected by blending alone, which motivated the use of high-purity UAE anorthosite for ELS-H. The younger gabbroic norite comes closest to lunar highland regolith among the natural analogues: its FeO (4.85 wt%) and CaO (16.6 wt%) are near the Apollo 16 average (5.37 and 15.6 wt%) and $Na_2O$ was below detection, although it is still too siliceous (51.1 wt% $SiO_2$) and too low in $Al_2O_3$ (18.9 wt%).

4. We used rocks from the Semail Ophiolite (UAE) to prepare two primary lunar simulants. ELS-H was designed to match the grain-size distribution and mineralogy of Apollo 16 regolith 64500/64501. It consists of 81.66 wt% anorthosite, 9.37 wt% pyroxene, 5.07 wt% basalt, and 2.84 wt% olivine, and its particle-size distribution falls within the envelope of Apollo 16 highland regolith. ELS-H is within about 1-2 wt% of the average Apollo 16 highland regolith for $SiO_2$ (46.2 wt%), $Al_2O_3$ (25.4 wt%), and MgO (5.86 wt%). CaO (18.8 wt%) is about 3 wt% higher and FeO (2.37 wt%) about 3 wt% lower. Future formulations will reduce these differences by adding more Fe- and Ti-bearing minerals. ELS-SV1 reproduces the Chandrayaan-3 APXS south polar composition: its $SiO_2$, $Al_2O_3$, and $K_2O$ fall within the measurement uncertainties, and its CaO (14.8 wt%) is identical.

5. On the $SiO_2$ variation diagrams, ELS-H and ELS-SV1 plot within or next to the Apollo 16 field. In contrast, most existing anorthosite-based simulants plot at higher $SiO_2$ (47-52 wt%) and $Na_2O$ (1.5-4 wt%), reflecting the sodic plagioclase of terrestrial anorthosites. Using a near-pure anorthite source (AN2, $An_{96-100}$) keeps $Na_2O$ below detection in both simulants. This allows ELS to reproduce the low-silica, sodium-poor character of lunar highland regolith more closely than most terrestrial simulants.

6. FTIR spectroscopy confirmed that AN2 is a high-purity anorthite with the sharpest, best-defined plagioclase bands, which supported its selection as the main simulant component. The simulants reproduce the characteristic anorthite bands, with minor pyroxene and olivine features masked by the dominant plagioclase. No O-H stretching bands were detected in the sorted anorthosite samples or prepared simulants, confirming that the selected material is free of hydrous alteration phases such as prehnite. Vis-NIR spectra (400-1300 nm) of 14 rock and mineral samples and three simulants show a weak plagioclase band near 1250 nm in the anorthosites, a clinopyroxene band near 1050 nm in PYX6, a broad mixed-pyroxene band near 900-1000 nm in PYX6A, and the composite 1000-1100 nm olivine absorption. The simulants show band centers of 950-1040 nm, within the range of terrestrial basalt, gabbro, and norite, and ELS-SV1 has the deepest absorption because of its higher olivine and ilmenite content.

7. Under ambient laboratory conditions, ELS-H and ELS-SV1 both have a thermal conductivity of 0.13 $W·m^{-1}·K^{-1}$, matching LHS-1 (0.13 $W·m^{-1}·K^{-1}$) and slightly exceeding AN2, LSP-2, and Exolith Lab anorthosite (0.11 $W·m^{-1}·K^{-1}$) measured with the same method. These values are one to two orders of magnitude higher than in situ lunar measurements because gas conduction through the pore spaces dominates heat transfer at atmospheric pressure.

Overall, this study shows that relatively young (~95-96 Ma) ophiolitic anorthosite can produce high-fidelity geochemical lunar simulants, despite its different petrogenetic history from lunar ferroan anorthosite. Because the source rocks are high-purity, locally available, and can be blended in controlled proportions, mission-specific simulants can be prepared within the UAE. These simulants can support upcoming lunar experiments such as MAGLUNAR, ELECTRA, and ONION, as well as our laboratory and ISRU studies. Nevertheless, the lower FeO content of the current formulations, secondary alteration phases in the available basalt, and the absence of space-weathering agglutinitic glass and nanophase metallic iron ($Fe^0$) in crushed terrestrial minerals still need to be considered for specialized applications. In future work, we will develop more refined versions of the Emirates Lunar Simulants, including an improved south polar highland simulant, a basalt-based mare simulant (ELS-M), and an Emirates Mars Simulant (EMS) using UAE geological resources.

## Acknowledgments

This work was supported by the New York University Abu Dhabi (NYUAD) Research Institute Grant CG014. NA is supported by the Kawader Research Assistantship Program. MM is supported by the Laidlaw Scholars program funded by the Laidlaw Foundation. We would like to thank undergraduate students Ghalyah Almatrooshi, Pedro Felix Fernandes, Aarya Sangeeth, Dencie Desrosiers, Arwa Alabbasi, Ghalia Fohami, and Mary Bryzh, and student intern Sara Alkaabi, for their contributions in the early stages of the project. This project utilized resources of NYUAD's Core Technology Platform (CTP); we thank CTP members Yao He, Matthew J. O'Connor, and Oraib Al Kaitan.

## Conflict of Interest

The authors declare no conflicts of interest relevant to this study.

## Open Research

All data supporting the findings of this study are openly available in the Zenodo repository (Krishnamoorthi et al., 2026) at https://doi.org/10.5281/zenodo.24744796. The dataset includes the supporting data files as well as the raw and processed measurements collected for the samples, covering X-ray fluorescence (XRF) geochemistry, grain-size distributions, powder X-ray diffraction (PXRD) analysis, SEM-EDS elemental analyses and maps, UV-Vis-NIR reflectance spectra, FTIR spectra, and thermal conductivity measurements obtained with a C-Therm TCi analyzer. Data are provided in open formats, including DPT, CSV, XLSX, TXT, and PDF. Figures were prepared using OriginPro 2026 and Microsoft Excel under NYUAD licenses, and PXRD data were processed using HighScore Plus (Malvern Panalytical).

## References

Ambrose, T. K., & Searle, M. P. (2019). 3-D Structure of the Northern Oman-UAE Ophiolite: Widespread, Short-Lived, Suprasubduction Zone Magmatism. *Tectonics*, 38(1), 233–252. https://doi.org/10.1029/2018TC005038

Anbazhagan, S., Venugopal, I., Arivazhagan, S., Chinnamuthu, M., Paramasivam, C. R., Nagesh, G., et al. (2021). A lunar soil simulant (LSS-ISAC-1) for the lunar exploration programme of the Indian Space Research Organisation. *Icarus*, 366, 114511. https://doi.org/10.1016/j.icarus.2021.114511

Ashwal, L. D., Morrison, D. A., Phinney, W. C., & Wood, J. (1983). Origin of Archean anorthosites: Evidence from the Bad Vermilion Lake anorthosite complex, Ontario. *Contributions to Mineralogy and Petrology*, 82(2–3), 259–273. https://doi.org/10.1007/BF01166620

Atri, D., Krishnamoorthi, V., AlMatrooshi, H. R., & Els, S. G. (2025). MAGLUNAR, ONION and ELECTRA: Experiments for Advancing Lunar Surface Science. *56th Lunar and Planetary Science Conference*, LPI Contribution No. 3090, p. 1568. https://ui.adsabs.harvard.edu/abs/2025LPICo3090.1568A

Austen, D. H., & Shafirovich, E. (2024). Thermophysical properties of lunar regolith simulant LHS-1 and ice sublimation kinetics in its mixtures with frozen water. *Thermochimica Acta*, 731, 179648. https://doi.org/10.1016/j.tca.2023.179648

Battler, M. M., & Spray, J. G. (2009). The Shawmere anorthosite and OB-1 as lunar highland regolith simulants. *Planetary and Space Science*, 57(14), 2128–2131. https://doi.org/10.1016/j.pss.2009.09.003

Benn, K., Nicolas, A., & Reuber, I. (1988). Mantle–crust transition zone and origin of wehrlitic magmas: Evidence from the Oman ophiolite. *Tectonophysics*, 151(1–4), 75–85. https://doi.org/10.1016/0040-1951(88)90241-7

Berger, J., Diot, H., Lo, K., Ohnenstetter, D., Féménias, O., Pivin, M., et al. (2013). Petrogenesis of Archean PGM-bearing chromitites and associated ultramafic–mafic–anorthositic rocks from the Guelb el Azib layered complex (West African craton, Mauritania). *Precambrian Research*, 224, 612–628. https://doi.org/10.1016/j.precamres.2012.10.005

Borg, L. E., Connelly, J. N., Boyet, M., & Carlson, R. W. (2011). Chronological evidence that the Moon is either young or did not have a global magma ocean. *Nature*, 477(7362), 70–72. https://doi.org/10.1038/nature10328

Boudier, F., & Nicolas, A. (2011). Axial melt lenses at oceanic ridges: A case study in the Oman ophiolite. *Earth and Planetary Science Letters*, 304(3–4), 313–325. https://doi.org/10.1016/j.epsl.2011.01.029

Coogan, L. A., Thompson, G., & MacLeod, C. J. (2002). A textural and geochemical investigation of high level gabbros from the Oman ophiolite: Implications for the role of the axial magma chamber at fast-spreading ridges. *Lithos*, 63(1–2), 67–82. https://doi.org/10.1016/S0024-4937(02)00114-7

Dowty, E., Prinz, M., & Keil, K. (1974). Ferroan anorthosite: A widespread and distinctive lunar rock type. *Earth and Planetary Science Letters*, 24(1), 15–25. https://doi.org/10.1016/0012-821X(74)90003-X

El Tokhi, M., El Din Mahmoud Amin, B., & Arman, H. (2016). Geochemical Characters of the Gabbroic Rocks in Ophiolite Sequences of North Hatta Area, United Arab Emirates. *Acta Physica Polonica A*, 130(1), 17–22. https://doi.org/10.12693/APhysPolA.130.17

Goodenough, K. M., Styles, M. T., Schofield, D., Thomas, R. J., Crowley, Q. C., Lilly, R. M., et al. (2013). Architecture of the Oman–UAE Ophiolite: Evidence for a Multi-Phase Magmatic History. In K. Al Hosani, F. Roure, R. Ellison, & S. Lokier (Eds.), *Lithosphere Dynamics and Sedimentary Basins: The Arabian Plate and Analogues* (pp. 23–42). Springer. https://doi.org/10.1007/978-3-642-30609-9_2

Graf, J. C. (1993). *Lunar Soils Grain Size Catalog* (NASA Reference Publication 1265). NASA. https://ntrs.nasa.gov/citations/19930012474

Grott, M., Knollenberg, J., & Krause, C. (2010). Apollo lunar heat flow experiment revisited: A critical reassessment of the in situ thermal conductivity determination. *Journal of Geophysical Research: Planets*, 115(E11), E11005. https://doi.org/10.1029/2010JE003612

Haskin, L. A., Helmke, P. A., Blanchard, D. P., Jacobs, J. W., & Telander, K. (1973). Major and trace element abundances in samples from the lunar highlands. *Proceedings of the Fourth Lunar Science Conference*, 2, 1275–1296.

Hoffmann, J. E., Svahnberg, H., Piazolo, S., Scherstén, A., & Münker, C. (2012). The geodynamic evolution of Mesoarchean anorthosite complexes inferred from the Naajat Kuuat Complex, southern West Greenland. *Precambrian Research*, 196–197, 149–170. https://doi.org/10.1016/j.precamres.2011.12.002

Horgan, B. H. N., Cloutis, E. A., Mann, P., & Bell, J. F. (2014). Near-infrared spectra of ferrous mineral mixtures and methods for their identification in planetary surface spectra. *Icarus*, 234, 132–154. https://doi.org/10.1016/j.icarus.2014.02.031

Houck, K. J. (1982). Petrologic variations in Apollo 16 surface soils. *Journal of Geophysical Research: Solid Earth*, 87(S01), A197–A209. https://doi.org/10.1029/JB087iS01p0A197

Ito, G., Moraetis, D., Flahaut, J., Ioannou, Z., & Pavlopoulos, K. (2026). Development of lunar and Martian simulants from Semail Ophiolite lithologies of the northern Al Hajar Mountains. *Planetary and Space Science*, 283, 106352. https://doi.org/10.1016/j.pss.2026.106352

Jordan, B., Fowler, A.-R., Mahmoud, B., El-Saiy, A., & Abdelghanny, O. (2008). Peperites and associated pillow lavas subjacent to the Oman Ophiolite. *Journal of Volcanology and Geothermal Research*, 173(3–4), 303–312. https://doi.org/10.1016/j.jvolgeores.2008.01.019

Jousselin, D., & Nicolas, A. (2000). The Moho transition zone in the Oman ophiolite: Relation with wehrlites in the crust and dunites in the mantle. *Marine Geophysical Researches*, 21(3), 229–241. https://doi.org/10.1023/A:1026733019682

Krishnamoorthi, V., Atri, D., Almatrooshi, G., Fernandes, P. F., Sangeeth, A., Desrosiers, D., & Alabbasi, A. (2025). Development of Lunar Simulants from Analog Sites in the United Arab Emirates. *56th Lunar and Planetary Science Conference*, LPI Contribution No. 3090, p. 1861. https://ui.adsabs.harvard.edu/abs/2025LPICo3090.1861K

Krishnamoorthi, V., Atri, D., AlMarei, N., Weston, J., Moseti, M., Pala, B., & Alhnawi, Z. (2026). *Supplementary Information for Emirates Lunar Simulant: A High-Fidelity Geochemical Lunar Simulant Derived from the Semail Ophiolite, United Arab Emirates* [Dataset]. Zenodo. https://doi.org/10.5281/zenodo.24744796

Li, Y., Liu, J., & Yue, Z. (2009). NAO-1: Lunar Highland Soil Simulant Developed in China. *Journal of Aerospace Engineering*, 22(1), 53–57. https://doi.org/10.1061/(ASCE)0893-1321(2009)22:1(53)

Long-Fox, J. M., Landsman, Z. A., Easter, P. B., Millwater, C. A., & Britt, D. T. (2023). Geomechanical properties of lunar regolith simulants LHS-1 and LMS-1. *Advances in Space Research*, 71(12), 5400–5412. https://doi.org/10.1016/j.asr.2023.02.034

Maier, W. D., Karykowski, B. T., & Yang, S.-H. (2016). Formation of transgressive anorthosite seams in the Bushveld Complex via tectonically induced mobilisation of plagioclase-rich crystal mushes. *Geoscience Frontiers*, 7(6), 875–889. https://doi.org/10.1016/j.gsf.2016.06.005

Mathew, N., Durga Prasad, K., Mohammad, F., Aasik, V., Vajja, D. P., Ram Prabhu, M., et al. (2025). Thermal conductivity of high latitude lunar regolith measured by Chandra’s Surface Thermophysical Experiment (ChaSTE) onboard Chandrayaan 3 lander. *Scientific Reports*, 15(1), 7535. https://doi.org/10.1038/s41598-025-91866-4

McKay, D. S., Carter, J. L., Boles, W. W., Allen, C. C., & Allton, J. H. (1994). JSC-1: A new lunar soil simulant. *Engineering, Construction, and Operations in Space IV*, 2, 857–866.

Moore, R. B., & Wolfe, E. W. (1987). *Geologic map of the east part of the San Francisco Volcanic Field, north-central Arizona* (Map MF-1960). U.S. Geological Survey. https://doi.org/10.3133/mf1960

Myers, J. S. (1988). Oldest known terrestrial anorthosite at Mount Narryer, Western Australia. *Precambrian Research*, 38(4), 309–323. https://doi.org/10.1016/0301-9268(88)90030-7

Nicolas, A., & Prinzhofer, A. (1983). Cumulative or Residual Origin for the Transition Zone in Ophiolites: Structural Evidence. *Journal of Petrology*, 24(2), 188–206. https://doi.org/10.1093/petrology/24.2.188

Rietveld, H. M. (1969). A profile refinement method for nuclear and magnetic structures. *Journal of Applied Crystallography*, 2(2), 65–71. https://doi.org/10.1107/S0021889869006558

Roy, A., Mallik, A., Hanna, K. D., Goepfert, T. J., & Hervig, R. L. (2025). Miyake-jima anorthite: A lunar crustal material analog. *American Mineralogist*, 110(1), 154–170. https://doi.org/10.2138/am-2023-9122-a

Saxena, S. K., Benimoff, A., & Pingitore, N. E. (1977). Moon: An albite depleted giant Skaergaard? *Contributions to Mineralogy and Petrology*, 60(1), 77–90. https://doi.org/10.1007/BF00372852

Searle, M. P. (1984). Alkaline peridotite, pyroxenite, and gabbroic intrusions in the Oman Mountains, Arabia. *Canadian Journal of Earth Sciences*, 21(4), 396–406. https://doi.org/10.1139/e84-043

Searle, M. P. (1988). Thrust tectonics of the Dibba zone and the structural evolution of the Arabian continental margin along the Musandam mountains (Oman and United Arab Emirates). *Journal of the Geological Society*, 145(1), 43–53. https://doi.org/10.1144/gsjgs.145.1.0043

Searle, M. P., Lippard, S. J., Smewing, J. D., & Rex, D. C. (1980). Volcanic rocks beneath the Semail Ophiolite nappe in the northern Oman mountains and their significance in the Mesozoic evolution of Tethys. *Journal of the Geological Society*, 137(5), 589–604. https://doi.org/10.1144/gsjgs.137.5.0589

Sotiriou, P., Polat, A., Kusky, T., & Windley, B. F. (2024). Early terrestrial and lunar anorthosites: Comparative geochemistry and evolutionary processes. *Geoscience Frontiers*, 15(6), 101914. https://doi.org/10.1016/j.gsf.2024.101914

Vadawale, S. V., Mithun, N. P. S., Shanmugam, M., Patel, A. R., Sinha, S., Goyal, S. K., et al. (2024). Chandrayaan-3 APXS elemental abundance measurements at lunar high latitude. *Nature*, 633(8029), 327–331. https://doi.org/10.1038/s41586-024-07870-7

Vannier, H., Horgan, B. H. N., Phillips, M., Eddy, M., Greenberger, R., & Udry, A. (2026). Visible to Near-Infrared Properties of Felsic Rocks: Plagioclase Detection Limits and Applications to Mars Orbital Spectra. *Journal of Geophysical Research: Planets*, 131(9), e2026JE009705. https://doi.org/10.1029/2026JE009705

Wang, Z., Zheng, Z., Jiang, L., Qin, Y., Zhu, J., Zhou, Y., et al. (2025). Microwave sintering of HUST-2 lunar highland regolith simulant: Effects on microstructure evolution, mechanical and thermal properties. *Construction and Building Materials*, 467, 140391. https://doi.org/10.1016/j.conbuildmat.2025.140391

Warren, P. H. (1990). Lunar anorthosites and the magma-ocean plagioclase-flotation hypothesis; importance of FeO enrichment in the parent magma. *American Mineralogist*, 75(1–2), 46–58.

Windley, B. F. (1970). Anorthosites in the Early Crust of the Earth and on the Moon. *Nature*, 226(5243), 333–335. https://doi.org/10.1038/226333b0

Wood, J. A., Dickey, J. S., Jr., Marvin, U. B., & Powell, B. N. (1970). Lunar anorthosites and a geophysical model of the Moon. *Science*, 167(3918), 602–604. https://doi.org/10.1126/science.167.3918.602

Xiao, X., Yu, S., Huang, J., Zhang, H., Zhang, Y., & Xiao, L. (2022). Thermophysical properties of the regolith on the lunar far side revealed by the in situ temperature probing of the Chang’E-4 mission. *National Science Review*, 9(11), nwac175. https://doi.org/10.1093/nsr/nwac175

Yamasaki, T., Maeda, J., & Mizuta, T. (2006). Geochemical evidence in clinopyroxenes from gabbroic sequence for two distinct magmatisms in the Oman ophiolite. *Earth and Planetary Science Letters*, 251(1–2), 52–65. https://doi.org/10.1016/j.epsl.2006.08.027

Zemeny, A., Sardisco, L., Quinteros, S., Mikesell, T. D., Pirrie, D., Rose, L., et al. (2024). The Luna Analog Facility testbeds (ESA, EAC): Contemporary characterization work of highland (LUMINA) and mare (EAC-1) lunar regolith simulants. *Frontiers in Space Technologies*, 5, 1510635. https://doi.org/10.3389/frspt.2024.1510635

Zeng, X., He, C., & Wilkinson, A. (2010). Geotechnical Properties of NU-LHT-2M Lunar Highland Simulant. *Journal of Aerospace Engineering*, 23(4), 213–218. https://doi.org/10.1061/(ASCE)AS.1943-5525.0000026

Zhang, C., Koepke, J., Wolff, P. E., Horn, I., Garbe-Schönberg, D., & Berndt, J. (2021). Multi-Stage Hydrothermal Veins in Layered Gabbro of the Oman Ophiolite: Implications for Focused Fluid Circulation in the Lower Oceanic Crust. *Journal of Geophysical Research: Solid Earth*, 126(8), e2021JB022349. https://doi.org/10.1029/2021JB022349

Zhou, S., Polat, A., Longstaffe, F. J., Yang, K., Fryer, B. J., & Weisener, C. (2016). Formation of the Neoarchean Bad Vermilion Lake Anorthosite Complex and spatially associated granitic rocks at a convergent plate margin, Superior Province, Western Ontario, Canada. *Gondwana Research*, 33, 134–159. https://doi.org/10.1016/j.gr.2015.08.014

Zhou, X., Liu, D., Bu, H., Deng, L., Liu, H., Yuan, P., et al. (2018). XRD-based quantitative analysis of clay minerals using reference intensity ratios, mineral intensity factors, Rietveld, and full pattern summation methods: A critical review. *Solid Earth Sciences*, 3(1), 16–29. https://doi.org/10.1016/j.sesci.2017.12.002